\pdfoutput=1
\documentclass[journal]{IEEEtran}
\usepackage{amsmath,amssymb,mathtools,bm}
\usepackage{booktabs,array,multirow}
\usepackage{graphicx}
\usepackage[T1]{fontenc}
\usepackage{algorithm}
\usepackage{algpseudocode}
\usepackage{tikz}
\usetikzlibrary{positioning,arrows.meta,fit,calc}
\usepackage{cite}
\usepackage{xcolor}
\usepackage[hypertexnames=false,colorlinks=true,linkcolor=blue!50!black,citecolor=green!40!black,urlcolor=blue!50!black]{hyperref}
\newtheorem{theorem}{Theorem}
\newtheorem{lemma}{Lemma}

\newtheorem{definition}{Definition}

\newcommand{\R}{\mathbb{R}}
\newcommand{\N}{\mathbb{N}}
\newcommand{\diag}{\operatorname{diag}}
\newcommand{\nrm}[1]{\lVert #1\rVert}
\newcommand{\one}{\mathbf 1}
\newcommand{\uf}[1]{^{\langle #1\rangle}}

\newcommand{\sTT}{S_{\rm QTT}}
\newcommand{\sspec}{S_{\rm spec}}
\hypersetup{pdftitle={Spectral Quantized Tensorization: One Compressed Log-Spectrum for All Powers of Covariance and Precision Operators},pdfauthor={Hiroki Hasegawa}}

\begin{document}

\title{Spectral Quantized Tensorization: One Compressed Log-Spectrum for All Powers of Covariance and Precision Operators}

\author{Hiroki~Hasegawa%
\thanks{This work was supported by the Japan Science and Technology Agency (JST) Support for Pioneering Research Initiated by the Next Generation (SPRING) under Grant JPMJSP2124 and by the Japan Society for the Promotion of Science (JSPS) Grant-in-Aid for Scientific Research (B) under Grant 24K02904.}%
\thanks{H. Hasegawa is with the Graduate School of Science and Technology, University of Tsukuba, Tsukuba, Japan.}%
\thanks{The Supplementary Material describes the code and recorded outputs that reproduce all figures and tables.}}

\markboth{}{}

\maketitle

\begin{abstract}
High-dimensional EEG, sensor-array and spatio-temporal signal processing applies several matrix functions of one structured covariance or precision operator $A$, such as whitening, sampling and Wiener filters. Tensor-train (TT) formats compress $A$, but a low TT rank does not carry over to its powers $A^\beta$. The usual TT approximation of each power $A^\beta$ itself needs a representation per exponent, tolerance and criterion. We therefore propose Spectral Quantized Tensorization (Spectral QT), which keeps a structured eigenbasis $V$ as it is and holds only the log-eigenvalues (log-spectrum) $\log\lambda$ as one quantized TT (QTT) $g$. All real powers $A^\beta\approx V\diag(e^{\beta g})V^{-1}$ share the QTT ranks of $g$ and one error guarantee. Spectral QT thus changes the unit of representation from one operator to the matrix-function family at $O(dR^2)$ numbers ($N=2^d$, QTT rank $R$). One log-spectral error $\gamma=\nrm{\log\lambda-g}_\infty$ bounds the relative per-signal error of every power by $\kappa_2(V)(e^{|\beta|\gamma}-1)$. For orthogonal $V$, the representation is positive definite, and $\gamma$ also bounds whitening, likelihood, sampling and Wiener errors. A certified TT-SVD computes $g$. On grids, one QTT served up to $100$ powers within this bound at constant storage. On $64$-channel EEG, it stored $2.6$--$9$ times fewer parameters than dense spectra in the same eigenbasis and, decompressed, was as fast. Per-operator TT matrices were $70$ times slower and $2.2\times10^3$ times larger, $250$ times from dense Kronecker factors. On a $2^{22}$-point sea-surface-temperature field, one QTT served likelihood, Wiener filtering, kriging and sampling with the lowest kriging error of all models and $534$ times fewer numbers than the raw estimate.
\end{abstract}


\section{Introduction}
\label{sec:intro}
\IEEEPARstart{M}{ultichannel} EEG and MEG, sensor arrays, spatio-temporal fields and graph signals are high-dimensional. For example, one $64$-channel EEG epoch of $256$ samples has $N=2^{14}$ entries, and its second-order model is an $N\times N$ covariance or precision operator. Such operators are often structured. Kronecker-product covariances model spatio-temporal EEG/MEG noise and MIMO channels \cite{werner2008kronecker,tsiligkaridis2013kronecker,demunck2002dipoles}, and Kronecker-sum precisions model multiway data \cite{greenewald2019teralasso}. Shifted Laplacians model fields on grids and on product graphs \cite{lindgren2011spde,borovitskiy2021matern} such as the time-vertex graph \cite{grassi2018timevertex}, and graph Fourier bases model stationary graph signals \cite{perraudin2017stationary,marques2017stationary}, with separable bases for jointly stationary time-vertex signals \cite{loukas2019stationary}.

\begin{figure*}[t]
\centering
\includegraphics[width=\textwidth]{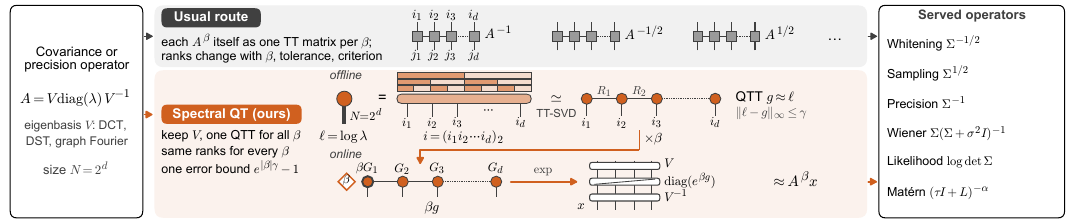}
\caption{Overview as a tensor diagram, where nodes are tensors and legs are indices. The usual route stores each power $A^\beta$ of a low-rank $A$ itself as a TT matrix (output legs $i_k$, input legs $j_k$), whose ranks change with $\beta$ (Fig.~\ref{fig:eeg}(e)). Spectral QT reshapes $\log\lambda$ into $d$ legs of size $2$ and stores one QTT $g$. Each power rescales only its first core and thus shares its ranks and one error bound.}
\label{fig:concept}
\end{figure*}

However, signal processing applies not the operator $A$ itself but matrix functions of it. Prewhitening applies $\Sigma^{-1/2}$ to a signal with covariance $\Sigma$ \cite{kessy2018whitening}, and Gaussian sampling applies $\Sigma^{1/2}$. LMMSE and Wiener filtering use $\Sigma^{-1}$ and $\Sigma(\Sigma+\sigma^2I)^{-1}$, Matérn-type fields have covariances $(\tau I+L)^{-\alpha}$ \cite{lindgren2011spde,borovitskiy2021matern}, and graph filters are functions of a Laplacian \cite{shuman2018chebyshev}. Moreover, one model often needs several of them, for whitening, sampling and likelihood evaluation, or for a sweep over the smoothness $\alpha$. The object to compute is therefore a family $A^{-1},A^{-1/2},A^{1/2},\dots$, that is, $\{A^\beta\}$ for several real $\beta$.

Kronecker structure and tensor trains (TT) compress $A$ efficiently. TT and quantized TT (QTT) formats store operators and signals of size $N=2^d$ in $d$ small cores, so storage and arithmetic scale with $d$ and the TT ranks instead of $N$ \cite{oseledets2011tt,khoromskij2011qtt,sidiropoulos2017tensor}. Accordingly, TT methods in signal processing \cite{cichocki2016tensor} typically \emph{assume} that the objects they process have low TT rank. However, a low TT rank of $A$ does not carry over to $A^\beta$. For example, the precision of a Gaussian Markov random field (GMRF) on a grid has TT-matrix rank two across the cut between the grid axes. Yet its covariance and coloring operators, and generically its whitening operator, have the largest exact TT rank their eigenbasis allows at that cut (Section~\ref{sec:growth}). Explicit low-rank QTT representations are known for the Laplacian in any dimension and for its inverse in one dimension \cite{kazeev2012laplace}, so the difficulty lies at the cut between axes. These operators are numerically compressible, so the usual TT approach represents each power $A^\beta$ itself as a TT matrix. However, the rank-minimal approximations differ for each exponent, tolerance and accuracy criterion, so this approach requires a different representation for each of these choices.

Existing methods therefore compress $A$ or approximate its functions one at a time. Exponential sums give low Kronecker and TT ranks for inverses and negative powers \cite{grasedyck2004,hackbusch2006,braess2005,beylkin2010revisited,casulli2023expsum}, and related bounds cover solutions of high-dimensional operator equations \cite{kressner2016uschmajew} and displacement-structured tensors \cite{shi2021compressibility}. Functions of Kronecker-structured matrices can be applied to vectors \cite{benzi2017,massei2021rational}, and quadrature formulas compute functions of matrices with small TT/QTT ranks \cite{bertaccini2020ttqtt}. Krylov and rational methods compute $A^\beta b$ matrix-free \cite{pleiss2020sqrt,bonito2015fractional}, and reduced bases give $A^\beta b$ for all fractional $\beta$ and one $b$ \cite{danczul2022reduced}. Closest to our setting, \cite{xiao2026provable} bound the TT ranks of the inverse of a Kronecker sum through its eigenvalue tensor and invert that tensor entrywise in TT format by a Newton iteration, and \cite{heidel2021fractional} compress the diagonal core $\lambda^\beta$ of FFT-diagonalized Laplacians. Matérn and Gaussian-process models have also been treated in TT and Tucker formats and by rational approximation \cite{dolgov2019kriging,litvinenko2019tucker,bolin2020rational,koenig2025gptt}. In signal processing, Kronecker-structured covariance estimation \cite{werner2008kronecker,tsiligkaridis2013kronecker,greenewald2019teralasso}, stationary graph processing \cite{perraudin2017stationary,marques2017stationary} and fast approximate graph Fourier transforms \cite{lemagoarou2018fastgft,frerix2019givens} exploit structure in $A$ or in its eigenbasis. Each of these routes can be efficient for one function. In most of them, however, the unit of representation is one matrix function or one request. For a family of powers, they share at most nodes, shifts, Krylov or reduced spaces, so they pay per power or per request (Section~\ref{sec:familyproblem}). The open question is thus not \emph{how to compress a high-dimensional $A$}. Instead, it is \emph{how to represent the matrix-function family $\{A^\beta\}$ of one $A$ efficiently and uniformly}, that is, by one compressed object whose cost does not grow with the number of powers and whose error is controlled for every power in signal-processing metrics.

We answer this question with \emph{Spectral Quantized Tensorization} (Spectral QT). Its key idea is to compress not the operators $A^\beta$ but the quantity that generates them, because $\lambda^\beta=e^{\beta\log\lambda}$ for every power. We therefore keep the structured eigenbasis $V$ of $A=V\diag(\lambda)V^{-1}$ as it is and compress only the log-eigenvalue vector $\log\lambda$, in signal-processing terms the log power spectrum. Since $N=2^d$, we quantize this vector into a $2\times\cdots\times2$ tensor and approximate it once by one QTT $g\approx\log\lambda$, that is, by a TT decomposition of the quantized tensor. Every power then follows as $A^\beta\approx V\diag(e^{\beta g})V^{-1}$, $\beta\in\R$. As the main consequence, the whole family of matrix powers, including whitening, sampling, precision and fractional filtering, shares the QTT ranks of $g$ and one guarantee on the per-signal error (Fig.~\ref{fig:concept}). The novelty therefore lies in changing the unit of representation from the individual operator to the whole matrix-function family, not in a faster or lower-rank approximation of one operator. Indeed, under the per-signal criterion, a direct approximation of a non-integer power needs about the rank of the log-spectrum (Experiment~1), and a dense spectrum in a fast eigenbasis serves the family exactly. The QTT compresses a non-separable one from $N$ to $O(dR^2)$ numbers under one certified error.

Section~\ref{sec:problem} formulates the family-serving problem, Section~\ref{sec:growth} shows by negative results why individual operators fail, and Section~\ref{sec:spectral} gives the constructive answer. Sections~\ref{sec:numerics} and~\ref{sec:real} validate it on grids and in EEG and sea-surface-temperature pipelines, and Section~\ref{sec:discussion} discusses its scope.

\section{Problem Formulation}
\label{sec:problem}

\subsection{Matrix functions of structured signal-processing operators}
We consider operators $A\in\R^{N\times N}$, $N=2^d$, that are diagonalizable with positive spectrum,
\begin{equation}
\label{eq:spectral}
A=V\diag(\lambda)V^{-1},\qquad \lambda\in(0,\infty)^N,
\end{equation}
and their matrix functions $f(A)=V\diag(f(\lambda))V^{-1}$ \cite{higham2008}. For symmetric $A$, we take $V$ orthogonal. In our applications, $A$ is a covariance $\Sigma$, a precision $\Sigma^{-1}$ or a shifted Laplacian. The object of interest is the family of powers $f(A)=A^\beta$, $\beta\in\R$, which contains whitening $\Sigma^{-1/2}$, coloring $\Sigma^{1/2}$, precision $\Sigma^{-1}$ and fractional smoothers $(\tau I+L)^{-\alpha}$. A general $f$ also covers $\log A$ and the Wiener filter. The structure of $V$ makes $N$ manageable. In the simplest case, $V=Q_1\otimes Q_2$ diagonalizes a Kronecker sum $A=H_1\otimes I+I\otimes H_2$, such as a product-graph Laplacian, a Kronecker-sum precision or the shifted grid Laplacian $\tau I+L$, whose negative powers are Matérn-type covariances. Jointly stationary multichannel and time-vertex signals keep a separable eigenbasis $V=U_S\otimes D_T$, but their joint spectrum $\lambda$ is generally non-separable. Otherwise, $V$ can be a product of few sparse orthogonal factors, such as $J$ Givens rotations of approximate fast graph Fourier transforms ($\mathrm{par}(V)=O(J)$) or brick-wall circuits (Section~\ref{sec:circuit}).

\subsection{Quantized tensor-train format and notions of complexity}
Throughout, we use the quantized TT (QTT) format \cite{khoromskij2011qtt,oseledets2010approx}. It identifies an index $i\in\{0,\dots,N-1\}$ with its bits $(i_1,\dots,i_d)$, $i_1$ most significant, and thus reshapes $x\in\R^N$ into a $2\times\cdots\times2$ tensor. The TT decomposition \cite{oseledets2011tt} of this tensor is $x_i=G_1[i_1]\cdots G_d[i_d]$ with $G_k[i_k]\in\R^{R_{k-1}\times R_k}$ and $R_0=R_d=1$. For $1\le q<d$, the unfolding $x\uf q\in\R^{2^q\times2^{d-q}}$ has the bits $1,\dots,q$ in its rows, and $r_q(x)=\operatorname{rank}x\uf q$ are the minimal QTT ranks. A QTT matrix has entries $X_{ij}=X_1[i_1,j_1]\cdots X_d[i_d,j_d]$. Its unfolding $X\uf q\in\R^{4^q\times4^{d-q}}$ collects the row and column bits $1,\dots,q$, its QTT ranks are $r_q(X)=\operatorname{rank}X\uf q$, and $r_{\rm QTT}(X)=\max_qr_q(X)$. Equivalently, $r_q(X)\le r$ if and only if $X=\sum_{k=1}^rB_k\otimes C_k$ with $B_k$ acting on the bits $\le q$ and $C_k$ on the bits $>q$ (the \emph{Kronecker rank across $q$}), and $X$ is \emph{separable across $q$} if $X=W_1\otimes W_2$ with this split. At a cut between Kronecker factors, $r_q$ is also the rank of a TT whose modes are the factors, so Section~\ref{sec:growth} applies to TT formats in general. Because operators act on signals, an approximation can be required to be accurate in norm or for every signal (Section~\ref{sec:numrank}), with different ranks.
\begin{definition}[complexity notions]
\label{def:notions}
Let $1\le q<d$ and $\eta\ge0$. The \emph{exact QTT ranks} of $X$ are $r_q(X)$ and $r_{\rm QTT}(X)$. Its \emph{approximate ranks} are $r_q(X;\eta)=\min\{r_q(Y):\nrm{X-Y}_2\le\eta\}$, those of a vector are $r_q(x;\eta)=\min\{r_q(y):\nrm{x-y}_\infty\le\eta\}$, and the relative \emph{$\varepsilon$-ranks} $r_q^\varepsilon(X)=r_q(X;\varepsilon\nrm X_2)$ and $r_q^\varepsilon(x)=r_q(x;\varepsilon\nrm x_\infty)$ are \emph{normwise}. The \emph{per-signal} $\varepsilon$-rank $\bar r_q^\varepsilon(X)$ of an invertible $X$ instead requires $\nrm{(X-Y)X^{-1}}_2\le\varepsilon$, that is, $\nrm{(X-Y)x}\le\varepsilon\nrm{Xx}$ for all $x$. The \emph{entrywise-relative} rank of a vector is $\bar r_q^\varepsilon(x)=\min\{r_q(y):|y_i-x_i|\le\varepsilon|x_i|\ \forall i\}$. The \emph{storage} $\sTT(X)\ge r_{\rm QTT}(X)^2$ is the least number of parameters of a QTT-matrix representation of $X$, and $\sTT(X;\varepsilon)$ is its minimum over $Y$ with $\nrm{X-Y}_2\le\varepsilon\nrm X_2$.
\end{definition}

\subsection{The family-serving problem}
\label{sec:familyproblem}
A pipeline applies $K$ functions $f_1,\dots,f_K$ of one operator, such as powers $A^{\beta_k}$ or the Wiener filter, to $B$ signals $x_b$. Each output $y_{bk}$ must meet the per-signal accuracy $\varepsilon$,
\begin{equation}
\label{eq:family}
\nrm{y_{bk}-f_k(A)x_b}\le\varepsilon\nrm{f_k(A)x_b},\qquad k\le K,\ b\le B.
\end{equation}
With offline cost $T_{\rm off}$, cost $T_{\rm on}$ per request $(f_k,x_b)$ and storage $S$, the \emph{family-serving problem} asks for small $T_{\rm off}+BK\,T_{\rm on}$ and $S$ for large $BK$ under \eqref{eq:family}, with positive definite covariance models. Its answer depends on the \emph{representation unit}, the object that a method compresses and stores. Krylov methods \cite{pleiss2020sqrt} store no unit and need only $O(N)$ workspace, but they pay $m_{\rm K}\sim\sqrt\kappa\log(1/\varepsilon)$ products with $A$ for every request, and a stopping rule sets their per-signal accuracy. Exponential sums and direct TT approximations take one operator as their unit. Exponential sums \cite{braess2005,beylkin2010revisited,casulli2023expsum} store $n_\beta$ Kronecker terms for each power, or $n$ terms shared by all powers at $n$ Kronecker products per signal. They meet \eqref{eq:family} by Theorem~\ref{thm:epsrank}(a$'$) and (b) and are positive definite. Direct TT approximations store $\sTT(A^\beta;\varepsilon)$ parameters in QTT format for each power and meet \eqref{eq:family} only if it is imposed, in which case symmetric ones are positive definite (Supplementary Section~S1). The classical spectral route takes the spectrum as its unit. With a fast eigenbasis, it stores the dense spectrum and applies $V\diag(\lambda^\beta)V^{-1}$ \cite{dietrich1997circulant,gilboa2015structured}, which gives every power exactly and positive definite with two transforms but costs $N$ numbers per non-separable model. We therefore seek a compressed unit that serves the whole family under one guarantee. Section~\ref{sec:growth} shows that an individual operator cannot be such a unit, and Section~\ref{sec:spectral} constructs one.

\section{Why Compressing Individual Matrix Functions Is Insufficient}
\label{sec:growth}
This section shows why the individual-operator unit cannot solve the problem of Section~\ref{sec:familyproblem}. The usual route starts from a low-rank $A$ and represents each power $A^\beta$ itself as one TT matrix, so the ranks of $A^\beta$ set its cost. We show that this unit fails in two ways. First, a low TT rank of $A$ does not imply a low TT rank of $A^\beta$ (Theorems~\ref{thm:transfer} and~\ref{thm:ksum}). Second, the approximate ranks are small but depend on the exponent, the tolerance and the accuracy criterion (Theorem~\ref{thm:epsrank}). Several ingredients are known, namely the reduction to the eigenvalue tensor \cite{heidel2021fractional,xiao2026provable}, Cauchy-type determinants and total positivity \cite{karlin1968}, and exponential sums \cite{braess2005,beylkin2010revisited,casulli2023expsum}. To our knowledge, the per-signal ranks and their transfer, the genericity results, Theorem~\ref{thm:epsrank}(b), the lower bound and the circuit bounds are new (proofs in Supplementary Sections~S1--S3 and~S5).

\subsection{Reduction to the transformed spectrum}
\begin{theorem}[transfer principle]
\label{thm:transfer}
Let $Q\in\R^{N\times N}$ be orthogonal, $A=Q\diag(\lambda)Q^\top$, $f$ defined on $\{\lambda_i\}$, $1\le q<d$ and $\eta\ge0$.
\begin{enumerate}
\item[(i)] If $Q$ is separable across $q$, the nonzero singular values of $f(A)\uf q$ and $f(\lambda)\uf q$ coincide. Hence $r_q(f(A))=r_q(f(\lambda))$.
\item[(ii)] If $Q$ is separable across $q$, then $r_q(f(A);\eta)=r_q(f(\lambda);\eta)$, attained by some $Q\diag(h)Q^\top$.
\item[(iii)] In general, $r_q(f(A);\eta)\le s_q(Q)^2\,r_q(f(\lambda);\eta)$, where $s_q(Q)=r_q(Q)$ is the operator Schmidt rank of $Q$.
\item[(iv)] If $Q$ is separable across $q$ and $f(\lambda_i)\ne0$, then $\bar r_q^\varepsilon(f(A))=\bar r_q^\varepsilon(f(\lambda))$, attained by some $Q\diag(h)Q^\top$.
\end{enumerate}
\end{theorem}
At a separable cut with an orthogonal eigenbasis (or unitary over $\mathbb C$), Theorem~\ref{thm:transfer} reduces the direct TT-matrix complexity of $f(A)$, exact or approximate, to that of the transformed spectrum $f(\lambda)$. Rank growth under $f$ reflects that entrywise nonlinear functions of low-rank arrays need not be low-rank. For a non-orthogonal separable $V$, exact ranks remain equal, but approximate ranks satisfy only a two-sided estimate with $\eta$ scaled by $\kappa_2(V)$. Part (ii) yields computable lower bounds.
\begin{lemma}[submatrix certificate]
\label{lem:certificate}
In the setting of Theorem~\ref{thm:transfer}(ii), let $F=f(\lambda)\uf q$ and let $S,T$ be sets of $k$ row and column indices. If $\sigma_{\min}(F[S,T])>k\eta$, then $r_q(f(A);\eta)\ge k$.
\end{lemma}

\subsection{Low-rank operators with maximal-rank powers}
\label{sec:ksum}
Let $A=H_1\otimes I_{2^{d-q}}+I_{2^q}\otimes H_2$, where symmetric $H_1$ and $H_2$ have eigenvalues $\mu^{(1)}_1,\dots,\mu^{(1)}_{n_1}$ and $\mu^{(2)}_1,\dots,\mu^{(2)}_{n_2}$, with $n_1=2^q$, $n_2=2^{d-q}$ and the maximal rank $m=\min(n_1,n_2)$. Then $\lambda_{(a,b)}=\mu^{(1)}_a+\mu^{(2)}_b$, so by Theorem~\ref{thm:transfer} the ranks of $f(A)$ at the cut $q$ are those of the $n_1\times n_2$ matrix $F_f=[f(\mu^{(1)}_a+\mu^{(2)}_b)]_{a,b}$.
\begin{theorem}[exact ranks of Kronecker sums]
\label{thm:ksum}
Let $A$ be a positive definite two-factor Kronecker sum as above and $q$ the cut between the factors.
\begin{enumerate}
\item[(a)] $r_q(A)\le2$, and $r_q(A^n)\le n+1$ for $n\in\N$, with equality if $n+1\le m$, the $\mu^{(1)}_a$ are distinct and the $\mu^{(2)}_b$ are distinct.
\item[(b)] If the $\mu^{(1)}_a$ are distinct and the $\mu^{(2)}_b$ are distinct, then $r_q(A^\beta)=m$ for every $\beta<0$.
\item[(c)] For $\beta\in(0,\infty)\setminus\N$ and for $f=\log$, $r_q(f(A))=m$ for all factor spectra $(\mu^{(1)},\mu^{(2)})\in\R^{n_1}\times\R^{n_2}$ with $\mu^{(1)}_a+\mu^{(2)}_b>0$ outside a closed Lebesgue null set (which may depend on $\beta$).
\item[(d)] In the cases (b) and (c), every tensor-ring representation of $f(A)$ has ring ranks with $r_0^{\rm TR}r_q^{\rm TR}\ge m$.
\end{enumerate}
\end{theorem}
Part (c) is generic for independently varying factor spectra and excludes identical factors $H_1=H_2$, as on an isotropic grid. For them, $F_f=[f(p_a+p_b)]$ with distinct $p_a>0$, and $[(p_a+p_b)^\beta]$ is singular only for $\beta\in\{0,1,\dots,m-2\}$ \cite{bhatia2015inertia}. Hence, with a simple factor spectrum, $r_q(A^\beta)=m$ for every other real $\beta$, and only $\log A$ rests on computation (Supplementary Table~III). Supplementary Section~S2 treats more than two factors and degenerate factor spectra. Although the precision has rank two at this cut, exact TT, QTT and tensor-ring formats are not closed under whitening and sampling, and whether this matters depends on approximate ranks.

\subsection{Dependence on exponent, tolerance and criterion}
\label{sec:numrank}
In floating point, exact ranks are not observable, so the relevant quantities are $\varepsilon$-ranks. We bound them through exponential sums $\sum_jc_je^{-t_jA}$, whose terms are Kronecker products when $A$ is a Kronecker sum, so the number of terms bounds the rank at every cut between factors. For $\alpha>0$ and $\varepsilon\in(0,1)$, let $\mathcal R_\alpha(\varepsilon)=\frac{3}{2\pi^2\alpha}\log^2(1/\varepsilon)(1+o(1))$ be the number of terms of a truncated trapezoidal rule (given explicitly in Supplementary Section~S3), and let $L_\varepsilon=\log(1+3\cdot2^{1+\alpha}/\varepsilon)$.
\begin{theorem}[$\varepsilon$-ranks of real powers]
\label{thm:epsrank}
Let $A=\sum_{i=1}^JI\otimes\cdots\otimes H_i\otimes\cdots\otimes I$ with symmetric $H_i$ be positive definite with condition number $\kappa$, let $q$ be a cut between two factors and $\varepsilon\in(0,1)$.
\begin{enumerate}
\item[(a)] For $\alpha>0$, there are $c_j,t_j>0$, $j=1,\dots,r\le \mathcal R_\alpha(\varepsilon)$, with $\nrm{A^{-\alpha}-\sum_jc_je^{-t_jA}}_2\le\varepsilon\nrm{A^{-\alpha}}_2$. Hence $r_q^\varepsilon(A^{-\alpha})\le \mathcal R_\alpha(\varepsilon)$, independently of the sizes of the $H_i$, of $d$ and of $\kappa$.
\item[(a$'$)] \emph{Per-signal accuracy.} With $r\le \mathcal R_\alpha(\varepsilon)+1+\frac{3L_\varepsilon}{2\pi^2}\log\kappa$ terms of the same form, $\nrm{(A^{-\alpha}-\sum_jc_je^{-t_jA})x}\le\varepsilon\nrm{A^{-\alpha}x}$ for all $x$. Hence $\bar r_q^\varepsilon(A^{-\alpha})\le \mathcal R_\alpha(\varepsilon)+1+\frac{3L_\varepsilon}{2\pi^2}\log\kappa$.
\item[(b)] For $\beta\in(0,\infty)\setminus\N$ and every integer $n>\beta$, $r_q^\varepsilon(A^\beta)\le(n+1)\,\mathcal R_{n-\beta}(\varepsilon\kappa^{\beta-n})$ and $\bar r_q^\varepsilon(A^\beta)\le(n+1)\,\bar r_q^\varepsilon(A^{\beta-n})$.
\end{enumerate}
\end{theorem}
The bounds rest on a truncated trapezoidal rule \cite{trefethen2014trap}, a variant of the sinc-quadrature arguments of \cite{grasedyck2004,hackbusch2006,bonito2015fractional}. As in \cite{casulli2023expsum} for $0<\alpha<1$, the count in (a) does not depend on $\kappa$, and the relative count (a$'$) has the form of \cite[Thm.~5]{beylkin2010revisited}. For $\alpha=1$, Zolotarev bounds give the $\kappa$-dependent count $O(\log(4\kappa)\log(1/\varepsilon))$ \cite{beckermann2017}, and a lower bound of $\log\kappa$ form holds with pessimistic constants (Supplementary Theorem~4).

Exact rank explosion and approximability are thus decoupled. For example, $r_{d/2}(A^{-1})=2^{d/2}$, whereas $r^\varepsilon_{d/2}(A^{-1})\le \mathcal R_1(\varepsilon)$ for all $d$. However, the cost of a direct representation depends on the exponent, the tolerance and the criterion. In particular, per-signal accuracy costs $O(L_\varepsilon\log\kappa)$ more terms than normwise accuracy, and whitening needs it where $\Sigma^{-1/2}$ is small. The reason is that a normwise bound does not control small outputs. For symmetric positive definite $A$, the bounds $\nrm{A^\beta-Y}_2\le\varepsilon\nrm{A^\beta}_2$ and $\nrm{A^\beta x}\ge\lambda_{\min}(A^\beta)\nrm x$ give only $\nrm{(A^\beta-Y)x}\le\varepsilon\kappa_2(A)^{|\beta|}\nrm{A^\beta x}$. The exponential sum of Theorem~\ref{thm:epsrank}(a) is of this kind, and its relative error at an eigenvalue $x$ reaches the order of $\varepsilon(x/\lambda_{\min})^{\alpha}$ in practice (Section~\ref{sec:exp-bench}). A direct approximation must therefore impose the per-signal criterion when it is built, as in (a$'$).

\subsection{Limits of the individual-operator unit}
\label{sec:unitlimits}
Theorems~\ref{thm:transfer}--\ref{thm:epsrank} thus show that no single operator can serve as one compact unit for the whole family. At separable cuts with an orthogonal eigenbasis, Theorem~\ref{thm:transfer} ties the ranks of every TT-matrix representation of $f(A)$ to those of $f(\lambda)$. Since $\lambda^\beta$ changes with $\beta$, each power needs its own representation, whose exact rank can be full (Theorem~\ref{thm:ksum}) and whose approximate rank changes with the exponent, the tolerance and the criterion (Theorem~\ref{thm:epsrank}). A family of $K$ operators then costs $K$ constructions and $K$ stored representations. Exponential sums can share nodes, because the nodes $t_k=e^{kh}/\lambda_{\min}$ depend on $\alpha$ only through $h$ and the truncation range. One dictionary $\{e^{-t_kA}\}$ with explicit weights thus serves all $\alpha$ and, with a factor $A^n$, all $\beta$ in bounded intervals, as contour-integral methods share shifts \cite{hale2008contour}, but its terms remain large Kronecker operators (Experiment~2b). Section~\ref{sec:spectral} therefore changes the unit to the one array from which all $\lambda^\beta$ follow.

\section{Spectral Quantized Tensorization}
\label{sec:spectral}
Section~\ref{sec:growth} showed that an individual operator cannot serve the family as one unit. As the constructive answer, this section introduces Spectral QT, which keeps the eigenbasis $V$ as it is and holds the log-eigenvalue vector as one QTT. We derive its family-wide guarantee, certified construction and complexity, and we then extend it to estimated log-spectra.

\subsection{Shared log-spectral representation}
\label{sec:shared}
A direct representation compresses the array $\lambda^\beta$, whose rank-minimal approximation changes with every exponent. However, all these arrays are functions of a single array, the log-spectrum $\ell=\log\lambda$, because \eqref{eq:spectral} gives
\begin{equation}
\label{eq:power}
A^\beta=V\diag(\lambda^\beta)V^{-1}=V\diag\bigl(e^{\beta\ell}\bigr)V^{-1},\qquad\beta\in\R,
\end{equation}
with the exponential taken entrywise. In signal-processing terms, $\ell$ is the log power spectrum in the eigen-domain of $V$, a log-PSD for stationary models and a log graph spectrum for graph models, and the domain of cepstral analysis and log-spectral distortion measures \cite{gray1980distortion}. We therefore keep $V$ as it is and replace only $\ell$ by one QTT vector $g$ (Section~\ref{sec:problem}) with entries $g_i=G_1[i_1]G_2[i_2]\cdots G_d[i_d]$ and QTT ranks $R_1,\dots,R_{d-1}$. The pair $(V,g)$ represents the operator
\begin{equation}
\label{eq:rep}
A_{V,g}:=V\diag(e^{g})V^{-1},\qquad A_{V,\ell}=A,
\end{equation}
in which only $g$ is compressed.\footnote{Not to be confused with the spectral tensor-train decomposition of \cite{bigoni2016spectraltt}, a functional TT with polynomial bases.} Since $A_{V,g}$ has eigenvectors $V$ and eigenvalues $e^{g_i}>0$, its powers and products follow from scaling $g$,
\begin{equation}
\label{eq:closure}
\begin{gathered}
A_{V,g}^\beta=V\diag(e^{\beta g})V^{-1}=A_{V,\beta g},\\
A_{V,g}^\beta A_{V,g}^{\beta'}=A_{V,(\beta+\beta')g},
\end{gathered}
\end{equation}
and $\log A_{V,g}=V\diag(g)V^{-1}$. The scaled vector is again a QTT and shares all cores with $g$ except the first, because $(\beta g)_i=(\beta G_1[i_1])G_2[i_2]\cdots G_d[i_d]$. Hence every power has the QTT ranks $R_q$ of $g$, and the whole family costs as much storage as one member, namely $\mathrm{par}(V)+\sum_q2R_{q-1}R_q$ numbers. For orthogonal $V$, $A_{V,g}=V\diag(e^g)V^\top$ is symmetric positive definite for any QTT approximation $g$, and \eqref{eq:closure} is the log-Euclidean structure of SPD matrices \cite{arsigny2007logeuclidean}. In contrast, truncating $\lambda$ or $\Sigma$ directly can produce indefinite matrices. The logarithmic parametrization of covariances is classical \cite{chiu1996matrixlog}. We add QTT compression with equal ranks for all powers.

\subsection{Family-wide per-signal error guarantee}
\label{sec:guarantee}
To choose $g$, we track how an error in $g$ propagates to the powers. Let $\delta=\ell-g$ be the log-spectral error, $\gamma=\nrm\delta_\infty$ and $\widehat A=A_{V,g}$. By \eqref{eq:closure}, the eigenvalues of $\widehat A^\beta$ are $e^{\beta g_i}=\lambda_i^\beta e^{-\beta\delta_i}$. Since $|1-e^x|\le e^{|x|}-1$, each eigenvalue has the relative error
\begin{equation}
\label{eq:relerr}
\frac{|\lambda_i^\beta-e^{\beta g_i}|}{\lambda_i^\beta}=\bigl|1-e^{-\beta\delta_i}\bigr|\le e^{|\beta|\gamma}-1.
\end{equation}
To pass from eigenvalues to signals, we factor the error operator through $A^\beta=V\diag(\lambda^\beta)V^{-1}$,
\begin{equation}
\label{eq:Mbeta}
A^\beta-\widehat A^\beta=V\diag\bigl(\lambda^\beta-e^{\beta g}\bigr)V^{-1}=M_\beta A^\beta,
\end{equation}
with $M_\beta=V\diag(1-e^{-\beta\delta})V^{-1}$. Applying \eqref{eq:Mbeta} to a signal $x$ and bounding $M_\beta$ by \eqref{eq:relerr} gives
\begin{equation}
\label{eq:uniform}
\begin{aligned}
\nrm{(A^\beta-\widehat A^\beta)x}&=\nrm{M_\beta A^\beta x}\\
&\le\nrm V_2\nrm{V^{-1}}_2\max_i\bigl|1-e^{-\beta\delta_i}\bigr|\,\nrm{A^\beta x}\\
&\le\kappa_2(V)\bigl(e^{|\beta|\gamma}-1\bigr)\nrm{A^\beta x}.
\end{aligned}
\end{equation}
In \eqref{eq:uniform}, $\kappa_2(V)$ measures how much the eigenbasis amplifies errors made in the eigen-domain, and it equals one for orthogonal $V$. The factor $e^{|\beta|\gamma}-1\approx|\beta|\gamma$ is the relative eigenvalue error, which grows linearly with the exponent. Because the bound is relative to $A^\beta x$, it guarantees the per-signal accuracy that a normwise direct approximation lacks (Section~\ref{sec:numrank}). For orthogonal $V$, writing $\widehat A^\beta=V\diag(e^{-\beta\delta}\lambda^\beta)V^\top$ also gives the Loewner bounds $e^{-|\beta|\gamma}A^\beta\preceq\widehat A^\beta\preceq e^{|\beta|\gamma}A^\beta$.

The bound \eqref{eq:uniform} turns the choice of $g$ into one problem for all exponents. Every $|\beta|\le\beta_*$ meets the per-signal tolerance $\varepsilon$ if $e^{\beta_*\gamma}-1\le\varepsilon$, and the most compact such $g$ solves
\begin{equation}
\label{eq:problem}
\min_g\ \max_q r_q(g)\quad\text{subject to}\quad\nrm{\ell-g}_\infty\le\gamma_t:=\frac{\log(1+\varepsilon)}{\beta_*}.
\end{equation}
The constraint of \eqref{eq:problem} bounds the maximum norm of one vector of length $N$, whereas a direct TT-matrix approximation bounds a norm of one $N\times N$ matrix per power. The family enters only through $\beta_*$, and for non-orthogonal $V$ the accuracy is $\kappa_2(V)\varepsilon$.

\subsection{Signal-processing operations under one error}
\label{sec:spmetrics}
For a covariance model $\Sigma=V\diag(\lambda)V^\top$ with orthogonal $V$, the standard operations act eigenvalue by eigenvalue, so each metric follows from $\delta$. The whitening operator $\widehat W=\widehat\Sigma^{-1/2}=A_{V,-g/2}$ maps $x\sim\mathcal N(0,\Sigma)$ to $\widehat Wx$ of covariance
\begin{equation}
\label{eq:white}
\widehat W\Sigma\widehat W^\top=V\diag\bigl(e^{-g/2}\lambda\,e^{-g/2}\bigr)V^\top=V\diag(e^{\delta})V^\top.
\end{equation}
Hence $\nrm{\widehat W\Sigma\widehat W^\top-I}_2=\max_i|e^{\delta_i}-1|\le e^\gamma-1$. With $|e^x-1|\le e^{x_+}|x|$, the normalized Frobenius error satisfies $E_{\rm white}:=\nrm{\widehat W\Sigma\widehat W^\top-I}_F/\sqrt N\le e^{\gamma_+}\nrm\delta_2/\sqrt N$, where $\gamma_+=\max_i(\delta_i)_+\le\gamma$ is the largest underestimate of the log-spectrum. The likelihood enters through the Gaussian divergence $\mathrm{KL}(\mathcal N(0,\Sigma)\,\|\,\mathcal N(0,\widehat\Sigma))=\frac12[\operatorname{tr}(\widehat\Sigma^{-1}\Sigma)-N-\log\det(\widehat\Sigma^{-1}\Sigma)]$. The same computation gives $\widehat\Sigma^{-1}\Sigma=V\diag(e^\delta)V^\top$, and with $e^x-1-x\le\frac12x^2e^{x_+}$ we obtain
\begin{equation}
\label{eq:kl}
\mathrm{KL}=\tfrac12\textstyle\sum_i\bigl(e^{\delta_i}-1-\delta_i\bigr)=\tfrac12d_{\rm IS}(\lambda,e^g)\le\tfrac{e^{\gamma_+}}4\nrm\delta_2^2,
\end{equation}
where $d_{\rm IS}$ is the Itakura--Saito divergence of the two spectra \cite{gray1980distortion}. Samples $\widehat x=\widehat\Sigma^{1/2}w$ with $w\sim\mathcal N(0,I)$ have the covariance $\widehat\Sigma=V\diag(e^{-\delta}\lambda)V^\top$, so $e^{-\gamma}\Sigma\preceq\operatorname{Cov}(\widehat x)\preceq e^\gamma\Sigma$. The Wiener filter $H=\Sigma(\Sigma+\sigma^2I)^{-1}=V\diag(w(\ell))V^\top$ has the gain $w(t)=(1+\sigma^2e^{-t})^{-1}$ as a function of the log-spectrum. Since $w'(t)=w(1-w)\le\frac14$, its approximation $\widehat H$ satisfies
\begin{equation}
\label{eq:wiener}
\nrm{H-\widehat H}_2=\max_i\bigl|w(\ell_i)-w(g_i)\bigr|\le\gamma/4
\end{equation}
for every noise level $\sigma^2>0$. Moreover, $(\log w)'=1-w\in(0,1)$ gives the per-signal bound $\nrm{(H-\widehat H)x}\le(e^\gamma-1)\nrm{Hx}$. The whitening error and the divergence depend on the RMS error $\nrm\delta_2/\sqrt N$ and, through $e^{\gamma_+}$, on the largest underestimate. In summary, \eqref{eq:uniform} covers the precision or LMMSE operator $\widehat\Sigma^{-1}=A_{V,-g}$ and every fractional power $A_{V,\alpha g}$, \eqref{eq:white} covers whitening and sampling, $\log\det\widehat\Sigma=\sum_ig_i$ and \eqref{eq:kl} cover the likelihood, and \eqref{eq:wiener} covers the Wiener filter. One $g$ thus serves all these operators with the single error $\delta$.

\subsection{Certified construction}
\label{sec:construct}
Problem \eqref{eq:problem} asks for a maximum-norm bound. We compute $g$ by the TT-SVD \cite{oseledets2011tt} of the quantized log-spectrum. The TT-SVD, however, discards singular values and thereby controls only the Frobenius norm. We therefore track the maximum-norm error through the TT-SVD sweep. The sweep starts from $W_1=\ell\uf1\in\R^{2\times2^{d-1}}$. At step $q$, it computes the SVD of $W_q\in\R^{2R_{q-1}\times2^{d-q}}$, keeps the $R_q$ leading left singular vectors $U_q$ as the core $G_q$, and passes $U_q^\top W_q$, reshaped to $2R_q\times2^{d-q-1}$, as $W_{q+1}$. The retained bases accumulate to $\Phi_q=(\Phi_{q-1}\otimes I_2)U_q$, $\Phi_0=1$, with orthonormal columns, and $W_q=(\Phi_{q-1}\otimes I_2)^\top\ell\uf q$. Let $P_q$ apply $\Phi_q\Phi_q^\top$ to the rows of the unfolding at $q$, with $P_0=I$. The ranges are nested and $g=P_{d-1}\ell$, so the error telescopes,
\begin{equation}
\label{eq:telescope}
\begin{gathered}
\ell-g=\textstyle\sum_{q=1}^{d-1}(P_{q-1}-P_q)\ell,\\
\bigl((P_{q-1}-P_q)\ell\bigr)\uf q=(\Phi_{q-1}\otimes I_2)(I-U_qU_q^\top)W_q.
\end{gathered}
\end{equation}
Entries are bounded by the spectral norm, which the orthonormal factor $\Phi_{q-1}\otimes I_2$ does not increase. Hence the $q$th term of \eqref{eq:telescope} is bounded entrywise by $\nrm{(I-U_qU_q^\top)W_q}_2=\sigma_{R_q+1}(W_q)$, and summing gives the certificate
\begin{equation}
\label{eq:cert}
\nrm{\ell-g}_\infty\le\bar\gamma:=\sum_{q=1}^{d-1}\sigma_{R_q+1}(W_q)\le\sum_{q=1}^{d-1}\sigma_{R_q+1}(\ell\uf q),
\end{equation}
where the last step uses that $W_q$ is a contraction of $\ell\uf q$. If we discard at every cut the singular values below $\gamma_t/(d-1)$, then $\bar\gamma\le\gamma_t$. The result is a feasible point of \eqref{eq:problem}, although not necessarily one of minimal rank, and \eqref{eq:uniform}--\eqref{eq:wiener} hold with $\bar\gamma$ in place of $\gamma$. The sweep accumulates the certificate without decompressing $g$. However, the certificate adds the errors of all $d-1$ cuts and can exceed the exact error $\hat\gamma=\nrm{\ell-g}_\infty$ by orders of magnitude. One decompression computes $\hat\gamma$.

Algorithm~\ref{alg:spectral} combines \eqref{eq:problem}, \eqref{eq:cert} and \eqref{eq:uniform}. Its offline phase solves \eqref{eq:problem} once by TT-SVD. In tolerance mode, it uses the threshold $\gamma_t/(d-1)$ and the certificate $\bar\gamma$. In cap mode, which Section~\ref{sec:real} uses for estimated spectra (Section~\ref{sec:estimated}), it uses a rank cap and the exact error $\hat\gamma$. Its online phase then serves any request $(\beta,x)$ with the guarantee \eqref{eq:uniform} for $A_\ell$.

\begin{algorithm}[t]
\caption{Spectral QT for repeated matrix-function evaluation}
\label{alg:spectral}
\begin{algorithmic}[1]
\Require transform routines $x\mapsto V^{-1}x$ and $y\mapsto Vy$ (and $\kappa_2(V)$ or a bound), the log-spectrum $\ell=\log\lambda\in\R^{2^d}$ (closed form or from factor eigenvalues) or an estimate of it, and either a tolerance $\varepsilon$ with exponent range $\beta_*$ or a rank cap $R_{\max}$
\Ensure QTT cores of $g$ and a bound $\bar\gamma\ge\nrm{\ell-g}_\infty$, and for each request $(\beta,x)$, $y\approx A_\ell^\beta x$ with $A_\ell:=V\diag(e^\ell)V^{-1}$ ($=A$ if $\ell=\log\lambda$, otherwise see Section~\ref{sec:estimated})
\Statex \textbf{Offline (once)}
\State $\gamma_t\gets\log(1+\varepsilon)/\beta_*$ (tolerance mode)
\State $W\gets\ell$ reshaped to $2\times2^{d-1}$, $\bar\gamma\gets0$
\For{$q=1,\dots,d-1$}
\State $[U,S,Z]\gets$ thin SVD of $W$
\State $R_q\gets\max(1,\#\{k:\sigma_k(W)>\gamma_t/(d-1)\})$, or $R_q\gets\min(R_{\max},\operatorname{rank}W)$ (cap mode)
\State $\bar\gamma\gets\bar\gamma+\sigma_{R_q+1}(W)$, core $G_q\gets U_{:,1:R_q}$
\State $W\gets S_{1:R_q}Z_{:,1:R_q}^\top$ reshaped to $2R_q\times2^{d-q-1}$
\EndFor
\State $G_d\gets W$ \Comment{$\nrm{\ell-g}_\infty\le\bar\gamma$, and $\bar\gamma\le\gamma_t$ in tolerance mode}
\State optionally decompress once, $\hat\gamma\gets\nrm{\ell-g}_\infty\le\bar\gamma$ \Comment{exact, $O(NR)$}
\Statex \textbf{Online (per request $(\beta,x)$)}
\State $\hat x\gets V^{-1}x$ \Comment{reused for all $\beta$ with the same $x$}
\State $w\gets\exp(\beta\,g)$ entrywise \Comment{decompress $g$ or use a dense cache}
\State $y\gets V(w\odot\hat x)$
\State \Return $y$ with $\nrm{y-A_\ell^\beta x}\le\kappa_2(V)(e^{|\beta|\gamma}-1)\nrm{A_\ell^\beta x}$, $\gamma\in\{\hat\gamma,\bar\gamma\}$
\end{algorithmic}
\end{algorithm}

\subsection{Computational and storage complexity}
\label{sec:algorithm}
\label{sec:roughness}
The SVDs of the offline sweep dominate the offline cost, and the two transforms dominate the online cost. Let $R=\max_qR_q$. The SVD at step $q$ acts on a $2R_{q-1}\times2^{d-q}$ matrix with $R_{q-1}\le\min(R,2^{q-1},2^{d-q+1})$ and costs $O(\min(R_{q-1},2^{d-q})^2\max(R_{q-1},2^{d-q}))$. These costs grow geometrically until $2^{q-1}\approx R$ and decay geometrically afterwards, so they sum to $O(NR)$. By the same argument, decompression costs $O(\sum_q2^qR_qR_{q+1})=O(NR)$. With $T_V$ the cost of applying $V$ or $V^{-1}$ to one vector, $T_\lambda$ the cost of obtaining $\ell$ and $\mathrm{par}(V)$ the storage of $V$, the offline cost, the cost per request and the storage are
\begin{equation}
\label{eq:cost}
\begin{gathered}
T_{\rm off}=T_\lambda+O(NR),\qquad T_{\rm on}=2T_V+O(N),\\
S=\mathrm{par}(V)+\textstyle\sum_q2R_{q-1}R_q\le\mathrm{par}(V)+2dR^2,
\end{gathered}
\end{equation}
where $T_{\rm on}$ assumes a dense cache of $g$, which adds $N$ to the storage. Without the cache, $T_{\rm on}=2T_V+O(NR)$. In tolerance mode, every request with $|\beta|\le\beta_*$ meets the relative accuracy $\kappa_2(V)\varepsilon$ with respect to $A_\ell$ by \eqref{eq:uniform}.

The rank $R$ in \eqref{eq:cost} depends on the shape of the log-spectrum. Ordering it by the labels that $V$ fixes, we write
\begin{equation}
\label{eq:logspec}
\ell=c\one+\textstyle\sum_{j=1}^sh_je_{a_j}+\nu,\qquad\varepsilon_\infty=\nrm\nu_\infty.
\end{equation}
Here the bulk level $c$ costs one rank. The $s$ spikes of log-heights $h_j$ at distinct labels $a_j$ model spectral lines, strong narrowband sources or the spikes of a spiked covariance model \cite{johnstone2001}, and the bulk roughness $\nu$ collects everything else. Each spike costs one rank. Indeed, $g^0=c\one+\sum_j(\ell_{a_j}-c)e_{a_j}$ is a sum of $s+1$ QTT vectors of rank one, so $r_q(g^0)\le s+1$. Moreover, $\ell-g^0$ equals $\nu$ outside the labels and zero on them, so $\nrm{\ell-g^0}_\infty\le\varepsilon_\infty$ for any number and heights of the spikes. In contrast, the roughness cannot be compressed below its own level. Suppose that $\nrm{\ell-g}_2\le\gamma_2\sqrt N$ for an RMS level $\gamma_2$. Then the unfolding $Y=(g-c\one-\sum_jh_je_{a_j})\uf q$ has rank at most $r_q(g)+1+s$ and lies within $\nrm{\nu\uf q-Y}_F=\nrm{\ell-g}_2\le\gamma_2\sqrt N$ of $\nu\uf q$. The Eckart--Young theorem therefore requires $\operatorname{rank}Y\ge\rho_q:=\min\{r:\sum_{k>r}\sigma_k(\nu\uf q)^2\le N\gamma_2^2\}$. With $\sum_{k>r}\sigma_k^2\ge\nrm\nu_2^2-r\sigma_1^2$, this gives
\begin{equation}
\label{eq:roughlb}
r_q(g)\ge\rho_q-1-s\ge\frac{\nrm\nu_2^2-N\gamma_2^2}{\nrm{\nu\uf q}_2^2}-1-s.
\end{equation}
For an i.i.d.\ Gaussian bulk $\nu_i\sim\mathcal N(0,\sigma^2)$ at the cut $q=d/2$, $\nrm\nu_2^2\approx N\sigma^2$ and $\nrm{\nu\uf q}_2\approx2\sigma N^{1/4}$, the norm of a $\sqrt N\times\sqrt N$ Gaussian matrix. Hence every $g$ within RMS error $\gamma_2<\sigma$ needs about $(1-\gamma_2^2/\sigma^2)\sqrt N/4$ ranks (with probabilities in Supplementary Section~S4). A smooth bulk costs few ranks. Suppose that $\lambda=b_0^{\,\vartheta}$ up to the spikes, for a Kronecker-sum spectrum $b_0=u\otimes\one+\one\otimes v$ of condition number $\kappa_0$ ($\vartheta=-\alpha$ for Matérn-type covariances). A Chebyshev polynomial $P$ of degree $n$ approximates $\ell=\vartheta\log b_0$ with error decaying like $(1+\kappa_0^{-1/2})^{-n}$, by \cite[Thm.~8.2]{trefethen2013} on a Bernstein ellipse. Since all $b_0^k=\sum_i\binom ki u^i\otimes v^{k-i}$, $k\le n$, have left factors in the span of $u^0,\dots,u^n$, $P(b_0)$ has rank at most $n+1$ at the factor cut $q$. Accuracy $\gamma$ then needs
\begin{equation}
\label{eq:smooth}
r_q(g)\le s+1+\bigl\lceil(\sqrt{\kappa_0}+1)\log_+(2|\vartheta|M_0\sqrt{\kappa_0}/\gamma)\bigr\rceil,
\end{equation}
with $M_0$ depending only on $\min b_0$ and $\max b_0$ (Supplementary Section~S4).
In summary, spikes cost one rank each and leave the accuracy untouched, and smooth bulks cost few ranks. Roughness, however, sets the accuracy, because fitting a rough bulk below its level costs $\Theta(\sqrt N)$ ranks. The bound \eqref{eq:smooth} is pessimistic, giving $223$ where the computed rank is $7$ (Matérn bulk of Supplementary Section~S7, $\gamma=10^{-3}$). The experiments therefore report computed ranks.

\subsection{The eigenbasis and the break-even point}
\label{sec:whenV}
\label{sec:circuit}
The costs \eqref{eq:cost} leave $T_V$, $T_\lambda$ and $\mathrm{par}(V)$ open, so whether the method pays off depends on how $V$ is obtained. In Case~I, $V$ is a known fast transform (DCT, DST or real DFT tensor products for stationary fields and product graphs with path or cycle factors), and $\lambda$ is known in closed form. In Case~II, $V$ is separable with general factors, as for arbitrary factor graphs and jointly stationary multichannel models with a spatial basis, the standard fast diagonalization of Kronecker-structured Gaussian processes \cite{gilboa2015structured}. In Case~III, $V$ is estimated once offline at a cost $T_{\rm fit}$, as separable factors (the spatial PCA basis of Section~\ref{sec:eeg}), as $J$ Givens rotations \cite{lemagoarou2018fastgft,frerix2019givens} or as a depth-$L$ circuit, for which every $A^\beta$ has an $O(Ld)$-parameter spectral description but generic exact QTT ranks $4^L$ (Supplementary Theorem~5, cf.\ \cite{pollmann2016}). A basis error $\nrm{V_{\rm true}-V}_2\le\eta$, with both bases orthogonal, adds at most $2\eta\nrm{A^\beta}_2$ to every power, uniformly in $\beta$ but only normwise. In Case~IV, $V$ is unknown and unstructured. The offline cost, the cost per request and the storage are $O(NR)$, $O(N\log N)$ and $O(dR^2)$ in Case~I, and $O(\sum_kn_k^3+NR)$, $O(N\sum_kn_k)$ and $O(\sum_kn_k^2+dR^2)$ in Case~II with factors of sizes $n_k$. Case~III adds $T_{\rm fit}$, a circuit costs $O(LdN)$ per request and $O(Ld+dR^2)$ storage, and Case~IV costs $O(N^3)$, $O(N^2)$ and $O(N^2)$.

A per-request competitor costs $T_{\rm dir}$ per request $(\beta,x)$. It is either a Krylov method with $m_{\rm K}(\beta,\varepsilon,\kappa)$ matrix--vector products or a direct representation built for each $\beta$. For $K$ independent requests, Spectral QT is cheaper if
\begin{equation}
\label{eq:breakeven}
\begin{gathered}
T_{\rm off}+K\,T_{\rm on}<K\,T_{\rm dir}\\
\iff\quad K>K^\ast:=\frac{T_{\rm off}}{T_{\rm dir}-T_{\rm on}}\qquad(T_{\rm on}<T_{\rm dir}),
\end{gathered}
\end{equation}
where $T_{\rm off}$ now includes $T_{\rm fit}$. The break-even number $K^\ast$ is the number of requests that amortize the offline phase. In Case~I, $T_{\rm on}=O(N\log N)$ does not depend on $\kappa$, $\beta$ or $\varepsilon$. In contrast, Krylov iteration counts grow like $\sqrt\kappa\log(1/\varepsilon)$, so $K^\ast=O(R/m_{\rm K})$. In Case~II, $T_{\rm on}=O(N^{3/2})$ for two factors of size $\sqrt N$ exceeds a Krylov request $O(m_{\rm K}N)$ once $\sqrt N\gtrsim m_{\rm K}$, so asymptotically the spectral route pays off only for ill-conditioned problems or high accuracy. In our range ($N\le2^{20}$), however, $K^\ast<1$ and $T_{\rm on}/T_{\rm Lanczos}$ stays near $1/110$ owing to dense BLAS-3 factor products (Table~\ref{tab:breakeven}). In Case~IV, $T_{\rm on}=O(N^2)$ exceeds a sparse Krylov request for $N\gtrsim m_{\rm K}$. For memory, the spectral route stores $S_{\rm sp}=\mathrm{par}(V)+S_{\rm QTT}(g)$ for all functions, whereas a per-power route stores at least $K\min_\beta S(\beta)$. The memory threshold $K^\ast_{\rm mem}=S_{\rm sp}/\min_\beta S(\beta)$ is below one in all experiments.

\subsection{Estimated log-spectra}
\label{sec:estimated}
In practice, $\ell$ is estimated. Suppose that the eigen-coefficients $z_m=V^\top x_m$ of $M$ snapshots are independent Gaussian with variances $\lambda_i$. Then $p_i=\frac1M\sum_mz_{m,i}^2$ is distributed as $\lambda_i\chi^2_M/M$, so $\log p_i$ has mean $\ell_i+\psi(M/2)-\log(M/2)$ and variance $\psi'(M/2)$. The bias-corrected estimate
\begin{equation}
\label{eq:estimate}
\widehat\ell_i=\log p_i-\psi(M/2)+\log(M/2)
\end{equation}
is therefore the true log-spectrum plus a rough bulk of RMS $\sqrt{\psi'(M/2)}$, from $0.054$ for $M=690$ to $\pi/\sqrt2\approx2.2$ for $M=1$. The bounds then measure the distance to the true log-spectrum, which splits into two parts,
\begin{equation}
\label{eq:split}
\delta=\ell-g=\delta_{\rm est}+\delta_{\rm QTT},\qquad\delta_{\rm est}=\ell-\widehat\ell,\quad\delta_{\rm QTT}=\widehat\ell-g,
\end{equation}
so that $\gamma\le\nrm{\delta_{\rm est}}_\infty+\nrm{\delta_{\rm QTT}}_\infty$ and $\nrm\delta_2\le\nrm{\delta_{\rm est}}_2+\nrm{\delta_{\rm QTT}}_2$, where $\delta_{\rm QTT}$ is computable and bounded by \eqref{eq:cert}. For few snapshots, $\delta_{\rm est}$ has a heavy right tail, which enters the whitening error and the divergence through $e^{\gamma_+}$ and makes the raw estimate whiten poorly (Supplementary Section~S7). Because the noise is rough, the bound \eqref{eq:roughlb} suggests that fitting below the noise level costs many ranks, whereas the smooth part and the lines above the noise cost few. As a by-product, QTT truncation then acts as a spectral smoother with a global low-rank prior across all cuts, unlike log-periodogram smoothing \cite{wahba1980logperiodogram} and the local sparsity prior of wavelet thresholding \cite{moulin1994wavelet,walden1998wavelet}. For estimated spectra, $\gamma$ then measures the change from $\widehat\ell$, not the error to $\ell$, so a rank cap replaces the tolerance of \eqref{eq:problem}. An idealized smoother shows how much a good truncation should change $\widehat\ell$. Let $g=P\widehat\ell$, where $P$ is an orthogonal projection that leaves the true log-spectrum unchanged, $P\ell=\ell$. Then $\delta=P\delta_{\rm est}$ and $\delta_{\rm QTT}=-(I-P)\delta_{\rm est}$, and Pythagoras gives
\begin{equation}
\label{eq:pythag}
\nrm\delta_2^2=\nrm{\delta_{\rm est}}_2^2-\nrm{\delta_{\rm QTT}}_2^2.
\end{equation}
The smoother removes the noise outside its range. If that range is small compared with $N$, its RMS change $\nrm{\delta_{\rm QTT}}_2/\sqrt N$ is therefore close to the noise level $\sqrt{\psi'(M/2)}$. A truncation that changes $\widehat\ell$ by less tends to refit the noise, and one that changes it by more tends to remove signal. We therefore select the rank cap on held-out data when they exist and otherwise take the largest cap whose RMS change still reaches the noise level (Section~\ref{sec:sst}). For the TT-SVD, $g=P_{d-1}\widehat\ell$ with a data-dependent $P_{d-1}$ that need not leave $\ell$ unchanged, so \eqref{eq:pythag} holds only approximately. Still, it predicts the error at the best rank closely for $M\le16$ (Supplementary Table~V).

\section{Validation on Grid Operators}
\label{sec:numerics}
This section tests the claims of Sections~\ref{sec:growth} and~\ref{sec:spectral} on grid operators with exact spectra. Unless stated otherwise, $A=\tau I+H\otimes I+I\otimes H$ with $H=\operatorname{tridiag}(-1,2,-1)$ of size $n=2^{d/2}$ is the shifted two-dimensional grid Laplacian. This operator is the precision of a first-order GMRF, and its powers $A^{-\alpha}$ are Matérn-type covariances. We use the orthonormal two-dimensional DST-I $V=Q\otimes Q$, $\tau=0.01$ ($\kappa\approx800$) and the cut $q=d/2$ between the grid axes. References are exact spectral evaluations in double precision. All timings are measured on one laptop (Supplementary Section~S10).

Experiment~1 (Supplementary Section~S6) tests the negative result of Section~\ref{sec:growth} for $\tau=0$. At the cut between the grid axes, $A^{-1}$ has exact rank $2^{d/2}$, up to $2^{11}$ at $N=2^{22}$, but its normwise $\varepsilon$-rank is at most $32$ for $\varepsilon=10^{-12}$. Experiment~2 compares the representation units of Section~\ref{sec:familyproblem} for a family $\{A^\beta\}$, a separate approximation of each $A^\beta$ (exponential sums or TSVD direct approximations, while Lanczos stores nothing and pays per request) and one QTT log-spectrum for every power (Algorithm~\ref{alg:spectral}). Experiment~2a tests whether this one object meets the per-signal target for every power, whereas each direct approximation depends on the exponent, the tolerance and the criterion (Theorem~\ref{thm:epsrank}). Experiment~2b tests the benefit of sharing across many powers and the break-even point \eqref{eq:breakeven}. In Experiment~2c (Supplementary Section~S6), one QTT with $1448$ parameters serves the whitening, coloring, precision and covariance operators of a Matérn-type field with RMS errors of $5\times10^{-5}$, and it attains the whitening bound $e^\gamma-1$ of \eqref{eq:white}. Supplementary Section~S7 tests the rank bounds of Section~\ref{sec:roughness} on spiked and rough spectra.

\subsection{Experiment 2a: single requests across powers}
\label{sec:exp-bench}
We compute $y=A^\beta x$ for $\beta\in\{-2,-1,-\frac12,\frac12,2\}$ and $N=2^{10},\dots,2^{22}$ at the target accuracy $\varepsilon=10^{-6}$. \emph{Spectral QT} (ours) is Algorithm~\ref{alg:spectral} in tolerance mode with $\beta_*=2$, so one certified QTT of $\log\lambda$ serves all $|\beta|\le2$, and its online time includes decompressing $g$. \emph{Dense spectrum} stores $\lambda$ without compression, and \emph{Lanczos} is matrix-free two-pass Lanczos with the five-point stencil. The \emph{exponential sum} is that of Theorem~\ref{thm:epsrank}(a), with (b) for $\beta=\frac12$ and two sparse products for $\beta=2$. The \emph{TSVD direct} approximation is the truncated SVD of $F_{t^\beta}$ at $q$ with the smallest rank that meets the maximum-norm accuracy $\varepsilon$ (Theorem~\ref{thm:transfer}(ii)), stored with dense Kronecker factors. Under the per-signal criterion, we use the exponential sum of Theorem~\ref{thm:epsrank}(a$'$), with $A^\beta=A^n\cdot A^{-(n-\beta)}$ for $\beta>0$, and the smallest rank $r$ whose truncation $F_r$ meets $|F_r-F_{t^\beta}|\le\varepsilon|F_{t^\beta}|$ entrywise. For $N\le4096$, we add a \emph{dense eigendecomposition}. The TSVD is optimal in the spectral and Frobenius norms but not in the maximum norm of Theorem~\ref{thm:transfer}(ii), so its rank is an upper bound, not a lower bound, on what direct TT methods like DMRG-type inversion \cite{oseledets2012inv} or AMEn \cite{dolgov2014amen} need, and its factors could be compressed.

\begin{figure*}[t]
\centering
\includegraphics[width=\textwidth]{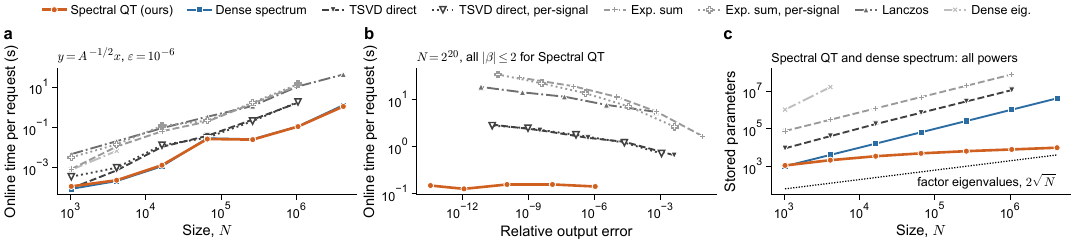}
\caption{Experiment 2a. \textbf{a},~Online time per request for $y=A^{-1/2}x$ versus $N$ at target accuracy $10^{-6}$, for normwise (filled) and per-signal (open) direct methods. The direct methods stop at $N=2^{20}$, where their dense factors need $10^7$--$10^8$ numbers. \textbf{b},~Online time per request versus the attained error at $N=2^{20}$ for targets $\varepsilon=10^{-2},\dots,10^{-10}$. \textbf{c},~Stored parameters versus $N$, with one $n\times n$ factor per Kronecker term. One spectral representation serves all powers, whereas a direct representation serves only one. Lower is better in all panels, and further left is better in \textbf{b}.}
\label{fig:bench}
\end{figure*}

With the fast eigenbasis, a spectral request costs two DSTs and $N$ exponentials. It takes $0.11$--$0.16$~s at $N=2^{20}$ with no systematic dependence on $\beta$, $\varepsilon$ or $\kappa$ (Fig.~\ref{fig:bench}, Supplementary Table~IV), whereas the competitors pay for every request or every power. Lanczos needs $110$--$280$ iterations ($6$--$14$~s). The TSVD direct approximation takes $1.4$--$1.7$~s online ($1.7$--$2.7$~s per-signal) plus $3.3$--$5.5$~s of construction per power, and the exponential sums take $4$--$17$~s plus construction. For $N\le2^{16}$, the direct approximations are sometimes faster online, but each must be built for each power, and its accuracy differs in meaning. For $\beta=-2$, the worst-case per-signal errors $\max_i|\hat f(\lambda_i)/\lambda_i^\beta-1|$ of the normwise direct approximations reach $1.3\times10^4$ (TSVD) and $2.3\times10^5$ (exponential sum) times the target, as Section~\ref{sec:numrank} predicts. Imposing the per-signal criterion lets them meet the tolerance, but only with more terms or ranks ($19$ instead of $10$ for $\beta=-2$). The exact error $\hat\gamma$ lies $12$--$160$ times below the certificate $\bar\gamma$ of \eqref{eq:cert}.

The QTT log-spectrum has $1.1\times10^3$--$1.0\times10^4$ parameters for $N=2^{10},\dots,2^{22}$ and serves every power. A direct representation serves one power and, at $N=2^{20}$, needs $10^7$--$10^8$ parameters with dense factors and $2.3\times10^4$ if its rank-$11$ diagonal is kept in the eigen-domain. Even with QTT-compressed factors, the direct $A^{-1/2}$ alone has $6$--$9$ times more parameters. Tightening the target from $\varepsilon=10^{-2}$ to $10^{-10}$ widens the gaps (Fig.~\ref{fig:bench}(b)). The exponential sums grow from $12$--$18$ to about $200$ terms (the $\log^2(1/\varepsilon)$ behavior of Theorem~\ref{thm:epsrank}(a)). The direct rank grows from $4$ to $19$ and the Lanczos time from $5.4$ to $18$~s, whereas the spectral time stays $0.13$--$0.16$~s. A direct route is preferable only for $\beta=2$, where two sparse products are exact and take $0.022$~s (Theorem~\ref{thm:ksum}(a)).

\subsection{Experiment 2b: repeated evaluation and break-even}
\label{sec:exp-repeated}
\begin{figure}[t]
\centering
\includegraphics[width=\columnwidth]{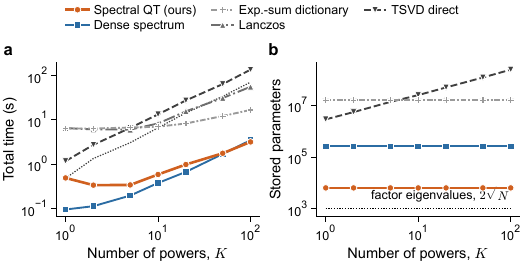}
\caption{Experiment 2b at $N=2^{18}$, with four signals per power and $\beta_*=2$. \textbf{a},~Total time (offline + online, lower is better) versus the number $K$ of requested powers. The dotted line shows the offline part of the TSVD direct route. A flatter curve means that each extra power costs less. \textbf{b},~Stored parameters (lower is better), with one $n\times n$ factor per Kronecker term for the direct methods. A flat line means that one representation serves all powers.}
\label{fig:repeated}
\end{figure}

Fig.~\ref{fig:repeated} applies $K\in\{1,2,5,10,20,50,100\}$ powers $\beta_k\sim U[-2,2]$ (nested sets) to the same $B=4$ signals at $N=2^{18}$, and every competitor may share work across powers. Algorithm~\ref{alg:spectral} ($\beta_*=2$) needs one certified TT-SVD and the forward transforms ($0.17$--$0.43$~s) and then $0.06$--$3.0$~s online for all $4K$ outputs, with $6.5\times10^3$ parameters for every $K$. The largest error, $1.7\times10^{-9}$, stays below the bound $e^{2\gamma}-1=5.1\times10^{-9}$ of \eqref{eq:uniform}. Lanczos shares one Krylov space per signal among all $K$ functions and takes $6.0$--$56$~s, because the hardest exponent sets its $280$ iterations. The shared exponential-sum dictionary of Section~\ref{sec:unitlimits} ($61$ terms for all $\beta\in[-2,2]$, per-signal errors at most $4.6\times10^{-7}$) has a constant storage of $1.6\times10^7$ parameters, and each power then costs only a reweighting ($17$~s in total at $K=100$). The TSVD direct route builds one representation per power, so its time grows from $1.2$ to $136$~s and its storage to $2.4\times10^8$ parameters.

\begin{table}[t]
\centering
\caption{Break-even point $K^\ast$ \eqref{eq:breakeven} of Spectral QT (ours) against Lanczos (existing) for $y=A^{-1/2}x$ at accuracy $10^{-6}$. Times are in seconds. $T_{\rm off}$ is the one-time cost of building the model, eigenbasis included, and $T_{\rm on}$ the cost of one request with cached $g$ (separate run from Supplementary Table~IV)}
\label{tab:breakeven}
\setlength{\tabcolsep}{3pt}
\footnotesize
\begin{tabular}{llrrrr}
\toprule
 & & \multicolumn{2}{c}{Spectral QT (ours)} & Lanczos & \\
\cmidrule(lr){3-4}\cmidrule(lr){5-5}
Case & $N$ & $T_{\rm off}$ & $T_{\rm on}$ & $T_{\rm Lanczos}$ & $K^\ast$\\
\midrule
I: two-dimensional & $2^{12}$ & $0.0026$ & $0.0002$ & $0.028$ & $0.093$\\
\phantom{I: }DST & $2^{16}$ & $0.094$ & $0.024$ & $0.281$ & $0.367$\\
 & $2^{20}$ & $0.787$ & $0.153$ & $9.97$ & $0.080$\\
\midrule
II: weighted & $2^{12}$ & $0.0071$ & $0.0003$ & $0.037$ & $0.194$\\
\phantom{II: }path $\oplus$ path & $2^{16}$ & $0.180$ & $0.0035$ & $0.398$ & $0.455$\\
 & $2^{20}$ & $2.81$ & $0.262$ & $29.2$ & $0.097$\\
\midrule
IV: dense & $2^{10}$ & $0.729$ & $0.0009$ & $0.014$ & $55.6$\\
\phantom{IV: }eigen- & $2^{11}$ & $4.10$ & $0.0026$ & $0.015$ & $331$\\
\phantom{IV: }decomp. & $2^{12}$ & $19.1$ & $0.0069$ & $0.020$ & $1.5\times10^{3}$\\
 & $2^{13}$ & $125$ & $0.024$ & $0.050$ & $4.8\times10^{3}$\\
\bottomrule
\end{tabular}
\end{table}

Table~\ref{tab:breakeven} answers the question of Section~\ref{sec:whenV} for independent requests by comparing Spectral QT with the existing matrix-free Lanczos method. Spectral QT pays one offline phase and then two transforms per request, whereas Lanczos needs no offline phase but iterates for every request. Case~I uses the analytic DST, and Case~II uses a Kronecker sum of two weighted path Laplacians with random weights in $[\frac12,2]$, which models an inhomogeneous medium without a fast transform, and applies it through dense factor products. In both cases, the whole offline phase of Spectral QT costs less than one Lanczos request, so $K^\ast<1$, and Spectral QT is faster from the first request. In Case~II, the errors of Spectral QT are near $10^{-10}$, whereas the Lanczos errors are $5\times10^{-8}$--$10^{-7}$. Case~IV uses the same shifted grid Laplacian on $n_1\times n_2$ grids, with the eigenbasis of Spectral QT from a dense eigendecomposition and sparse matrix--vector products for Lanczos. There, $K^\ast$ grows from $56$ to $4.8\times10^3$ for $N=2^{10},\dots,2^{13}$, so Lanczos is preferable unless very many requests are made.

\section{Validation in Signal-Processing Pipelines}
\label{sec:real}
This section tests the family representation in real pipelines, where the log-spectrum is estimated and several operators act on the same signals. The proposed method, labeled \emph{Spectral QT (ours)}, applies Algorithm~\ref{alg:spectral} to an estimated log-spectrum and evaluates every operator as $V\diag(e^{\beta g})V^\top$. Unlike structured and parametric covariance models, it imposes neither an additive nor a parametric form on $\log\lambda$. The eigenbasis yields a dense spectrum, the raw estimate, which serves every power. The main question is whether one QTT of this spectrum serves the pipeline operators as fast and accurately with fewer numbers, and what it saves over per-operator compression at one per-signal target. A secondary question is whether noise-level truncation (Section~\ref{sec:estimated}) helps with scarce data.

\subsection{Experiment 3: 64-channel EEG}
\label{sec:eeg}
We use the PhysioNet EEG Motor Movement/Imagery dataset \cite{schalk2004bci2000,schalk2009eegmmidb,goldberger2000physionet} with $64$ channels at $160$~Hz. Runs R01--R10 serve for training ($\approx690$ epochs of $T=256$ samples per subject) and runs R11--R14 for testing ($\approx310$ epochs), with channel means removed per run. Held-out comparisons use all $105$ subjects with regular recordings, and the few-snapshot sweep and the cost comparison use S001--S010. In analogy with joint time-vertex stationarity \cite{loukas2019stationary}, we model an epoch $X\in\R^{64\times T}$ by $\Sigma=V\diag(\lambda)V^\top$ with $V=U_S\otimes D_T$, where $U_S$ is the spatial PCA basis of the training epochs (Case~III) and $D_T$ the orthonormal DCT-II in time. Then $N=2^{14}$, and $\lambda$ is a joint spatial--spectral spectrum. We estimate its logarithm by \eqref{eq:estimate} from $M$ epochs, leaving noise of level about $\sqrt{\psi'(M/2)}$. Besides the Spectral QT model, we fit five models of $\log\lambda$ in the same basis, the raw estimate, the \emph{separable} model, a cepstral lifter along frequency, a two-dimensional extension of wavelet thresholding \cite{moulin1994wavelet,walden1998wavelet} and the truncated SVD at the space$|$time cut. The separable model is additive in the log domain and corresponds to a Kronecker-product covariance $\Sigma_S\otimes\Sigma_T$ \cite{werner2008kronecker,tsiligkaridis2013kronecker,demunck2002dipoles} with $\Sigma_T$ diagonal in $D_T$. Validation on runs R09--R10 (two-fold cross-validation for $M$ epochs) selects ranks, orders and thresholds. The test metrics are the Whittle negative log-likelihood (NLL) per coefficient, which differs from \eqref{eq:kl} by a constant, and the Wiener-filter output SNR for test epochs in $0$~dB white noise.

\begin{figure*}[t]
\centering
\includegraphics[width=\textwidth]{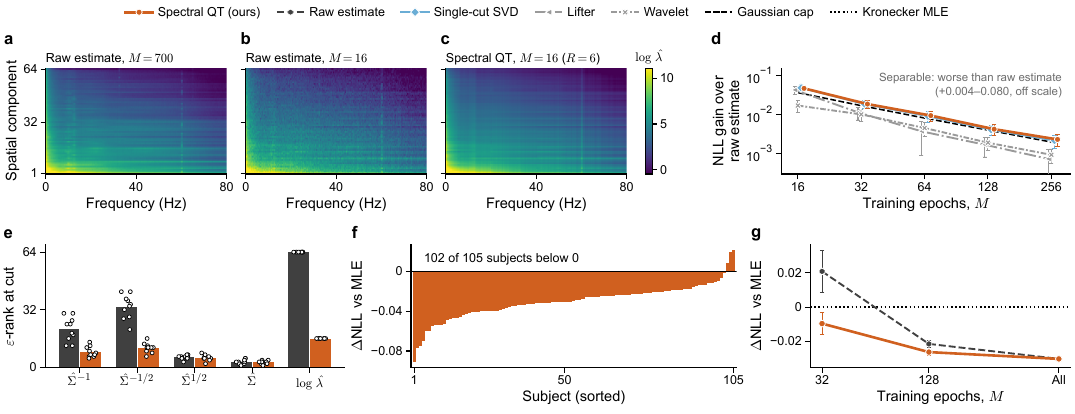}
\caption{Experiment 3, EEG. \textbf{a}--\textbf{e},~DCT basis $V$, S001--S010. \textbf{a},~Estimated log joint spectrum of S001 from all $M=700$ training epochs. \textbf{b},~Raw estimate from $M=16$ epochs. \textbf{c},~Spectral QT model (ours) from the same epochs at the cross-validated rank. Panels \textbf{a}--\textbf{c} share one color scale. A spectrum closer to \textbf{a} has less estimation noise. \textbf{d},~Held-out NLL gain over the raw estimate versus $M$ (log scale, mean\,$\pm$\,s.e., higher is better). The separable model is worse than the raw estimate (off scale). \textbf{e},~Direct TT-matrix $\varepsilon$-ranks ($\varepsilon=10^{-2}$) of $\widehat\Sigma^\beta$ and maximum-norm rank of $\log\widehat\lambda$ ($\gamma=\log1.01$) at the space$|$time cut from all training epochs (bars show means, dots show subjects). Bars that change with the power mean that each power needs its own direct representation. \textbf{f},~\textbf{g},~Spectral QT model in the eigenbasis $V'$ of the Kronecker MLE versus the MLE, $105$ subjects. \textbf{f},~Held-out NLL difference per subject (sorted, all epochs). \textbf{g},~Mean\,$\pm$\,s.e. of the difference when the MLE, $V'$ and the log-spectrum are estimated from $M$ epochs. In \textbf{f},~\textbf{g}, below zero means that Spectral QT fits better.}
\label{fig:eeg}
\end{figure*}

The estimated log-spectra are rough. With all training epochs, the split-half estimate of the log-spectral noise in S001--S010 is $0.070$ (SD $0.016$), above the Gaussian value $0.054$, and the raw log-spectrum has \emph{full} maximum-norm rank $64$ at the space$|$time cut for $\gamma=\log1.01$ (Fig.~\ref{fig:eeg}(e)), as \eqref{eq:roughlb} predicts. By Theorem~\ref{thm:transfer}, the normwise direct ranks of $\widehat\Sigma^\beta$ at $\varepsilon=10^{-2}$ range from $3$ for $\widehat\Sigma$ to $34$ for $\widehat\Sigma^{-1/2}$. Smoothing by the Spectral QT model (QTT rank $16$) lowers them to $3$--$11$.

Experiment~3a tests whether one QTT serves the family of this pipeline. It applies four operators of the Spectral QT model in the DCT basis (precision, whitening, coloring and Wiener filter) to all test epochs ($\approx1230$ requests per subject) and compares all routes at one per-signal target (Table~\ref{tab:eegfamily}). Building the model once, including the spatial basis (Case~III), takes $0.37$~s, and processing one request with it $0.8$~ms. The per-signal criterion forces the direct representations to nearly full rank at the space$|$time cut ($31$--$64$ of $64$ even at $\varepsilon=10^{-2}$), so they store $2.2\times10^3$ times more parameters and are $70$ times slower online. The dense spectrum and the four spectra held in $V$ are as fast as the Spectral QT model. Of the storage gap, a factor of $250$ comes from the dense Kronecker factors, $3.4$ from serving the family with one spectrum, and $2.6$ from the QTT, which holds a dense cache of $g$ while timed. One QTT per $f_k(e^g)$, the unit of \cite{xiao2026provable,heidel2021fractional} in QTT format, needs ranks $60$--$128$ at $\varepsilon=10^{-3}$ and $19$ times more parameters, more than the four dense spectra. The spectral route thus pays off from the first request, eigenbasis included ($K^\ast,K^\ast_{\rm mem}<1$).

\begin{table}[t]
\centering
\caption{Experiment 3a. Four operators of one EEG model (means over S001--S010). Model building is a one-time cost, and signal processing applies the operators to all test epochs. The error is the largest per-signal relative error to Spectral QT (ref.), and the held-out NLL is the model accuracy}
\label{tab:eegfamily}
\setlength{\tabcolsep}{2pt}
\footnotesize
\begin{tabular}{@{}lrrrrr@{}}
\toprule
 & model [s] & signal [s] & & error vs. & held-out\\
method & building & processing & parameters & model & NLL\\
\midrule
Spectral QT (ours) & $0.367$ & $1.02$ & $7848$ & ref. & \multirow{5}{*}{\begin{tabular}{@{}c@{}}$2.352$\\[1pt](same\\model)\end{tabular}}\\
dense spectrum & $0.367$ & $1.02$ & $2.0\times10^{4}$ & ref. & \\
per-operator spectra$^c$ & $0.367$ & $0.95$ & $7.0\times10^{4}$ & ref. & \\
direct, $\varepsilon=10^{-3}$ & $0.923$ & $71.0$ & $1.7\times10^{7}$ & $7\times10^{-5}$ & \\
Lanczos, $3200$ steps$^a$ & $0.367$ & $>$$1582$ & $2.0\times10^{4}$ & $1\times10^{-1}$ & \\
separable model$^b$ & $0.350$ & $1.07$ & $4416$ & -- & $2.436$\\
\bottomrule
\end{tabular}\\[2pt]
\parbox{\columnwidth}{\footnotesize\raggedright $^a$Matrix-free, error of the precision operator. $^b$A different model. $^c$The four $f_k(e^g)$ held densely in $V$. Its signal-processing time comes from a separate run in which Spectral QT took $0.92$~s.}
\end{table}

Experiment~3b tests whether the same QTT is also an accurate covariance model. With all training epochs and a median of $3752$ parameters ($23\%$ of the raw estimate), the Spectral QT model achieves a lower NLL than the raw estimate in $101$ of the $105$ subjects (median difference $-0.0007$, mean $+0.0004$, as it loses $0.14$ in S021, where validation selected rank $2$). It also outperforms the lifter, wavelet and single-cut SVD models in $99$, $89$ and $80$ subjects, although all lie within $0.001$ of the raw estimate in mean. The separable model is worse in every subject ($+0.057\pm0.009$, mean\,$\pm$\,s.e., in NLL and $-0.62$~dB in Wiener SNR), which indicates a non-separable joint spectrum. The other models differ by at most $0.01$~dB in SNR.

The diagonal model in $V$ is itself an approximation, mostly because of the temporal DCT (Supplementary Section~S8). The unrestricted Kronecker maximum-likelihood estimate (MLE) $\Sigma_S\otimes\Sigma_T$, fitted by the flip-flop algorithm \cite{dutilleul1999mle,werner2008kronecker} with a full $256\times256$ temporal factor, has a held-out NLL $0.191\pm0.011$ lower than the Spectral QT model in $V$, in $104$ of $105$ subjects. However, the MLE is itself a spectral model. Its log-spectrum $\log\lambda_S\oplus\log\lambda_T$ in its eigenbasis $V'=U_S'\otimes U_T'$ has rank two at the space$|$time cut, so the representation of Section~\ref{sec:spectral} contains it as the additive special case. Replacing this additive log-spectrum by the estimated one lowers the NLL by a further $0.030\pm0.002$ and raises the Wiener SNR by $0.20$~dB, each in $102$ of $105$ subjects (Wilcoxon $p=2\times10^{-18}$ for the NLL, Fig.~\ref{fig:eeg}(f)). The raw estimate in $V'$ achieves this gain as well, which indicates that it comes from the non-additive log-spectrum. The QTT keeps it with $3752$ parameters in addition to the $34976$ of the MLE. With few epochs, however, smoothing becomes essential (Fig.~\ref{fig:eeg}(g)). At $M=32$, the raw estimate in $V'$ is worse than the MLE ($+0.021$, better in only $44$ subjects), whereas the Spectral QT model is better ($-0.010$, $92$ subjects, Supplementary Section~S8). The DCT-based results therefore measure the costs of serving the family and the effect of smoothing, not the best EEG model.

\begin{figure}[t]
\centering
\includegraphics[width=\columnwidth]{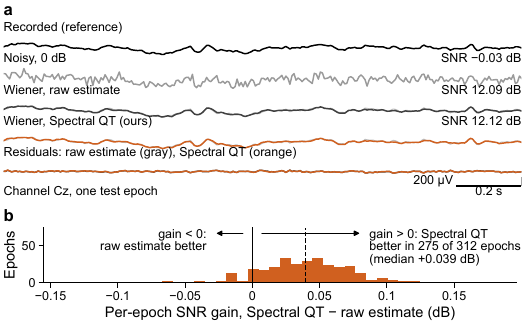}
\caption{Experiment 3, Wiener denoising of one EEG test epoch (S001, channel Cz, $M=16$ as in Fig.~\ref{fig:eeg}(b),(c), QTT rank $6$). \textbf{a},~From top, the recorded epoch (reference), the epoch with white noise at $0$~dB, the Wiener estimates with the raw and the Spectral QT log-spectrum (reference in light gray) and their residuals. SNRs are over all $64$ channels, and the epoch has the median gain of Spectral QT. A smaller residual means better denoising. \textbf{b},~Per-epoch SNR gain over all test epochs, with the epoch of \textbf{a} dashed. A positive gain means that Spectral QT gives a higher SNR than the raw estimate.}
\label{fig:eegdenoise}
\end{figure}

Smoothing gains more in the DCT basis with fewer snapshots (Fig.~\ref{fig:eeg}(b)--(d), Supplementary Table~VI). Spectral QT improves the held-out likelihood over the raw estimate for every subject and $M$, and from $M=16$ it outperforms the separable, lifter and wavelet models in $7$--$10$ of $10$ subjects, with the single-cut SVD closest. For $M\ge32$, its improvement slightly exceeds the Gaussian cap, the largest gain under Gaussian estimation noise ($-0.018$ versus $-0.017$ at $M=32$). As \eqref{eq:pythag} predicts, the selected truncation changes the raw log-spectrum by RMS $0.06$--$0.11$, about each subject's split-half noise level ($0.06$--$0.12$). Wiener SNR gains are small ($0.005$--$0.16$~dB), as \eqref{eq:wiener} suggests. In Fig.~\ref{fig:eegdenoise}, both Wiener filters raise the SNR from $0$ to about $12$~dB, and Spectral QT wins in $275$ of $312$ test epochs, but only by a median $0.04$~dB.

\begin{figure*}[t]
\centering
\includegraphics[width=\textwidth]{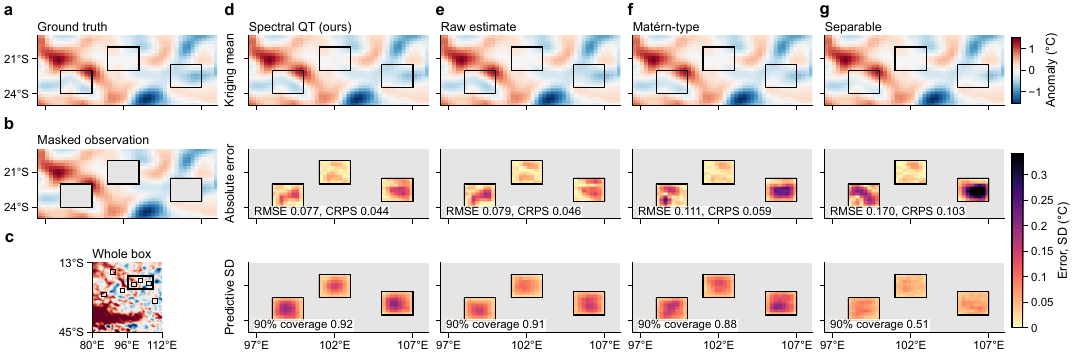}
\caption{Experiment 4, kriging of hidden blocks on one test day (25 December 2014, $N=2^{22}$). \textbf{a},~Observed anomaly in a $6^\circ\times11.5^\circ$ window with three of the $64$ hidden $8\times8$-cell, $8$-day blocks of the segment. \textbf{b},~The observation without the blocks. \textbf{c},~The whole box with the window (thick frame) and the blocks of that day. \textbf{d}--\textbf{g},~For each model, the kriging mean (top), the absolute error (middle) and the predictive standard deviation from $16$ conditional samples (bottom), on common color scales. A lighter error map means a better prediction. A reliable model shows large deviations where its errors are large. RMSE is over $13$ test segments, and CRPS and $90\%$-interval coverage over the first $8$. Predicting the training mean gives an RMSE of $0.82^\circ$C.}
\label{fig:sstmaps}
\end{figure*}

\subsection{Experiment 4: sea-surface temperature fields}
\label{sec:sst}
Experiment~4 tests a pipeline that applies several operators of one model to a field that is large in all three dimensions and has a fast eigenbasis (Case~I). We use daily sea-surface-temperature anomalies of NOAA OISST v2.1 \cite{huang2021oisst} on a land-free box of the South Indian Ocean ($45^\circ$S--$13^\circ$S, $80^\circ$E--$112^\circ$E, $128\times128$ cells of $0.25^\circ$) from September 1981 to August 2026, using only gap-free runs of days. We model a segment of $T=256$ days as a stationary Gaussian field with the orthonormal three-dimensional DCT-II as $V$, so $N=2^{22}$. Of $51$ segments, the $38$ up to September 2014 serve for training (the last $8$ select the rank cap) and the $13$ after it for testing. Besides the Spectral QT model and the raw estimate, we fit by Whittle likelihood the separable model, a three-factor Kronecker covariance, and a Matérn-type spectrum $\lambda=s(k^2+a_t\mu_t+a_y\mu_y+\mu_x)^{-\alpha}$, where $\mu$ are the eigenvalues of the one-dimensional Neumann Laplacians. The pipeline uses the whole family, since the likelihood needs $\log\lambda$, Wiener filtering $\Sigma(\Sigma+\sigma^2I)^{-1}$, kriging the precision $Q=\Sigma^{-1}$ and conditional simulation $\Sigma^{1/2}$. Kriging predicts $64$ hidden blocks of $8\times8$ cells$\times8$ days per test segment ($0.8\%$ of the entries) by the conditional mean $x_H=-Q_{HH}^{-1}Q_{HO}x_O$, computed by conjugate gradients preconditioned with the exact blocks of $Q$ on the holes (at most four iterations to residual $10^{-6}$). Conditional samples $u+\mathrm{krig}(x-u)$ with $u=\Sigma^{1/2}w$ give the continuous ranked probability score (CRPS) and the $90\%$-interval coverage (Supplementary Section~S9).

\begin{figure}[t]
\centering
\includegraphics[width=\columnwidth]{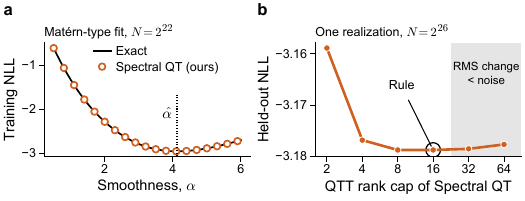}
\caption{Experiment 4. \textbf{a},~Profiled training NLL of the Matérn-type spectrum versus $\alpha$, exact (line) and from one QTT of its base (circles). Circles on the line mean that one QTT gives the exact likelihood for every $\alpha$. \textbf{b},~Held-out NLL of Spectral QT versus its rank cap (lower is better). The circle marks the cap that the noise-level rule selects without held-out data. A circle at the minimum means that this rule finds a near-optimal cap. Shaded caps change the estimate by less than its noise level and thus likely fit noise. The Matérn-type ($-3.035$) and separable ($-2.454$) models lie above the range.}
\label{fig:sstsweep}
\end{figure}

One QTT log-spectrum serves all these operations with $534$ times fewer numbers than the raw estimate. It is slightly better in held-out NLL ($-3.270$ versus $-3.260$), Wiener SNR ($15.48$ versus $15.44$~dB), CRPS and kriging RMSE, the last in all $13$ segments ($-2.9\pm0.4\%$, Wilcoxon $p=2\times10^{-4}$). Its $90\%$ intervals cover $0.92$, above the $0.88$ expected with $16$ samples. The Matérn-type model ($-3.123$, $14.62$~dB) is less accurate, and the separable model ($-2.712$, $7.35$~dB) fails (Supplementary Table~VIII). In Fig.~\ref{fig:sstmaps}, the Matérn-type model misses the right block, and the separable model pairs the largest errors with the smallest deviations. The truncation again changes the raw estimate by about its noise level (RMS $0.236$ versus $\sqrt{\psi'(19)}=0.232$). One QTT of the Matérn base gives the profiled likelihood for all $56$ exponents $\alpha\in[0.5,6]$ to $6\times10^{-12}$ (Fig.~\ref{fig:sstsweep}(a)).

The secondary question is sharpest for a single realization. Training on the first $4096$ days of the longest gap-free run (from July 1998) and testing on the next $4096$ gives $N=2^{26}$. The raw estimate is then one periodogram ($M=1$, noise level $\sqrt{\psi'(1/2)}\approx2.2$) of $537$~MB, whose near-zero values make its held-out NLL useless. Without held-out data, the noise-level rule of Section~\ref{sec:estimated} selects cap $16$ ($9896$ numbers), within $10^{-5}$ of the best cap in held-out NLL. For larger caps, the RMS change falls below the noise level, which suggests noise refitting (Fig.~\ref{fig:sstsweep}(b)). The TT-SVD takes $1.4$~s at $N=2^{22}$ and $19$~s at $N=2^{26}$, and a request $0.21$~s at $N=2^{22}$.

\section{Discussion}
\label{sec:discussion}
The results support the problem, key idea and main consequence of Section~\ref{sec:intro}. Exact ranks of the powers explode (Theorems~\ref{thm:transfer} and~\ref{thm:ksum}, Experiment~1), and approximate ranks depend on exponent, tolerance and criterion (Theorem~\ref{thm:epsrank}, Experiment~2a, Fig.~\ref{fig:eeg}(e)). The key idea leaves only a dependence on the exponent range $\beta_*$, because every power of $A_{V,g}$ keeps the QTT ranks of $g$ \eqref{eq:closure}. As its main consequence, one certified QTT served all powers on grids within one bound \eqref{eq:uniform}. On real data, it served the EEG and sea-surface-temperature pipelines.

The advantage is therefore not that a QTT is always of lower rank or more accurate than an individual approximation. Under the per-signal criterion, a direct approximation of one non-integer power needs about the rank of the log-spectrum on grids, and a dense spectrum in the same eigenbasis is exact and equally fast. The advantage is that one QTT log-spectrum serves several matrix functions under one guarantee, relative to $\widehat\ell$ on real data. Against a dense spectrum, it saves only storage, and only for non-separable spectra ($2.6$ and $534$ times here). Smoothing is a secondary effect. A good truncation removes about the estimation noise \eqref{eq:pythag}, but as a smoother it is competitive, not best (Supplementary Section~S7).

These results show when each route is preferable. Spectral QT can pay off when a fast or separable eigenbasis exists and one model serves several functions or requests. It paid off with fast, separable ($N\le2^{20}$) and estimated EEG eigenbases ($K^\ast<1$). Lanczos and exponential sums pay per request or power at costs growing with $\kappa$ or $1/\varepsilon$, and shared nodes close much of the time gap, not the storage gap (Experiment~2b). Matrix-free methods suit dense eigenbases ($K^\ast\approx50$--$5\times10^3$), and sparse products for integer powers. Log-spectra rough at the required accuracy need $\Theta(\sqrt N)$ ranks. The Kronecker MLE is a special case, not a competitor (Section~\ref{sec:eeg}).

Several limitations remain. The rank results need a separable cut, an orthogonal eigenbasis for approximate ranks and two factors with simple spectra, and the $\kappa$-free bounds are normwise and for negative powers. We measured costs only on grids (Cases~I, II and~IV) and for one estimated $64\times64$ basis, and we did not test the case where the storage saving may matter most, many models held at once. We did not compare rational Krylov methods \cite{massei2021rational} and timed EEG only in the DCT basis.

\section{Conclusion}
\label{sec:conclusion}
A low TT rank of a covariance or precision operator $A$ does not carry over to its powers, and individual approximations depend on exponent, tolerance and criterion. Spectral QT therefore keeps the structured eigenbasis $V$ as it is and compresses only the shared log-eigenvalue vector, once, as one QTT $g\approx\log\lambda$. All real powers $A^\beta\approx V\diag(e^{\beta g})V^{-1}$ then share the QTT ranks of $g$, and one certified error $\gamma$ bounds the per-signal error of every power. This changes the unit of representation from the individual operator to the family.

In the experiments, one QTT log-spectrum served every requested power at constant storage. On real data, it stored $2.6$--$534$ times fewer numbers than dense spectra with about the accuracy of the raw estimate, was as fast once decompressed on EEG, and gave the most accurate kriging of all models. Future work will close the $\log(1/\varepsilon)$ gap between the $\varepsilon$-rank bounds, construct structured eigenbases from matrix--vector products, and test the method where many dense spectra must be held at once. The method does not pay off for dense eigenbases, separable spectra or log-spectra rough at the required accuracy. Outside these cases, one compressed log-spectrum serves an entire matrix-function family.

\section*{Acknowledgment}
The author used Claude Code (Anthropic) to revise the text and proofread the English in all sections of the manuscript and Supplementary Material, including the restructuring and rewording of sentences. The author also consulted it on how to visualize the results in Figs.~1--10 and Tables~I--VIII. In addition, the author asked it for advice on writing the code for the experiments in Sections~\ref{sec:numerics} and~\ref{sec:real} and Supplementary Sections~S6--S10 and for the figure scripts. The author reviewed and verified all suggested text, visualizations, and code and takes full responsibility for the content of this article. The author declares no conflicts of interest.

\clearpage
\setcounter{section}{0}
\renewcommand{\thesection}{S\arabic{section}}
\renewcommand{\citeform}[1]{SR#1}
\makeatletter\def\@biblabel#1{[SR#1]}\makeatother
\twocolumn[{\centering\pdfbookmark[0]{Supplementary Material}{supplement}%
{\Huge Supplementary Material for ``Spectral Quantized Tensorization: One Compressed Log-Spectrum for All Powers of Covariance and Precision Operators''\par}\vspace{2.5em}}]

\noindent Sections~\ref{sup:basic}--\ref{sup:circuit} contain the proofs omitted from the main text, Sections~\ref{sup:exact}--\ref{sup:sst} the details and further results of the experiments, and Section~\ref{sup:impl} the implementation. Figures, tables, theorems, lemmas and equations continue the numbering of the main text, so that lower numbers refer to it.

\section{Basic Facts and Proof of Theorem~\ref{thm:transfer}}
\label{sup:basic}
A matrix acts on the bits $\le q$ (or $>q$) if it is of the form $W\otimes I_{2^{d-q}}$ (or $I_{2^q}\otimes W$).
\begin{lemma}[unfoldings]
\label{lem:basic}
Let $1\le q<d$, $X,Y\in\R^{N\times N}$ and $x\in\R^N$.
(a)~$r_q(X)\le r$ if and only if $X=\sum_{k=1}^rB_k\otimes C_k$ with $B_k\in\R^{2^q\times2^q}$, $C_k\in\R^{2^{d-q}\times2^{d-q}}$. Hence $r_q(X+Y)\le r_q(X)+r_q(Y)$ and $r_q(XY)\le r_q(X)r_q(Y)$.
(b)~If $W=W_1\otimes W_2$ and $W'=W'_1\otimes W'_2$ with invertible $W_1,W'_1$ acting on the bits $\le q$ and $W_2,W'_2$ on the bits $>q$, then $r_q(WXW')=r_q(X)$. If the four factors are orthogonal, $(WXW')\uf q$ and $X\uf q$ have the same singular values.
(c)~The nonzero singular values of $\diag(x)\uf q$ are those of $x\uf q$.
(d)~$r_q(X)\le4\,r_{q-1}(X)$ ($r_0=1$), and every QTT-matrix representation of $X$ has at least $r_q(X)^2$ parameters. For vectors, $2$ replaces $4$.
\end{lemma}
\begin{IEEEproof}
(a) is the SVD of $X\uf q=\sum_k\operatorname{vec}(B_k)\operatorname{vec}(C_k)^\top$. (b) $W(B\otimes C)W'=(W_1BW'_1)\otimes(W_2CW'_2)$, and $B\mapsto W_1BW'_1$ is invertible, and orthogonal in the Frobenius inner product for orthogonal factors. (c) $\diag(x)=\sum_{a,b}x_{(a,b)}E_{aa}\otimes E_{bb}$, so $\diag(x)\uf q$ contains $x\uf q$ in the rows $(a,a)$ and columns $(b,b)$ and zeros elsewhere. (d) $X\uf{q-1}=UV^\top$ with $r_{q-1}$ columns gives a factorization of $X\uf q$ with $4r_{q-1}$ columns, and QTT ranks $R_k\ge r_k(X)$ give $\sum_k4R_{k-1}R_k\ge4r_{q-1}r_q\ge r_q^2$ parameters.
\end{IEEEproof}
If $Q=Q_1\otimes Q_2$ is orthogonal, $Q_1^\top Q_1\otimes Q_2^\top Q_2=I$ forces $Q_1^\top Q_1=cI$, $Q_2^\top Q_2=c^{-1}I$, so rescaled factors are orthogonal.

\emph{Proof of Lemma~\ref{lem:certificate}.} Let $h$ attain $r_q(f(\lambda);\eta)$ and $H=h\uf q$. If $\operatorname{rank}H\le k-1$, then $H[S,T]$ is singular and $\sigma_{\min}(F[S,T])\le\nrm{F[S,T]-H[S,T]}_F\le k\eta$. \hfill$\blacksquare$

\emph{Proof of Theorem~\ref{thm:transfer}.} (i) Since $f(A)=Q\diag(f(\lambda))Q^\top$ with $Q=Q_1\otimes Q_2$, Lemma~\ref{lem:basic}(b) and~(c) apply.
(iii) Let $h$ attain $r=r_q(f(\lambda);\eta)$ and $Y=Q\diag(h)Q^\top$. Then $\nrm{f(A)-Y}_2=\nrm{f(\lambda)-h}_\infty\le\eta$, and $Q=\sum_{t\le s}B_t\otimes C_t$, $\diag(h)=\sum_{k\le r}D_k\otimes E_k$ give $r_q(Y)\le s^2r$.
(ii) ``$\le$'' is (iii) with $s_q(Q)=1$. Conversely, let $\nrm{f(A)-Y}_2\le\eta$ with $r_q(Y)=r$, so $Q^\top YQ=\sum_{k\le r}B_k\otimes C_k$. Its diagonal $h_{(a,b)}=\sum_k(B_k)_{aa}(C_k)_{bb}$ has $\operatorname{rank}h\uf q\le r$ and $|h_i-f(\lambda_i)|=|e_i^\top Q^\top(Y-f(A))Qe_i|\le\eta$.
(iv) If $|h_i-f_i|\le\varepsilon|f_i|$ with $f=f(\lambda)$, $f_i\ne0$, then $Y=Q\diag(h)Q^\top$ has $\nrm{(X-Y)X^{-1}}_2=\max_i|1-h_i/f_i|\le\varepsilon$ for $X=f(A)$, and $r_q(Y)=r_q(h)$. Conversely, if $\nrm{(X-Y)X^{-1}}_2\le\varepsilon$ and $h$ is the diagonal of $Q^\top YQ$, then $r_q(h)\le r_q(Y)$ as in (ii). With $M=Q^\top(X-Y)X^{-1}Q$, $f_i-h_i=M_{ii}f_i$, so $|h_i-f_i|\le\varepsilon|f_i|$. A matrix that commutes with $A$ thus attains the per-signal rank. \hfill$\blacksquare$

\emph{Positive definiteness and non-orthogonal bases.} Let $X$ be symmetric positive definite and $Y$ symmetric with $\nrm{(X-Y)x}\le\varepsilon\nrm{Xx}$ for all $x$, $\varepsilon<1$. If $Yv=\mu v$, $\nrm v=1$, $\mu\le0$, then $\nrm{(X-Y)v}^2=\nrm{Xv}^2-2\mu v^\top Xv+\mu^2\ge\nrm{Xv}^2$, a contradiction. Per-signal approximations are therefore positive definite (Section~\ref{sec:familyproblem}), whereas normwise ones are if $\varepsilon\kappa_2(X)<1$. For a separable non-orthogonal $V$, the arguments of (ii) and (iii) with $Y=V\diag(h)V^{-1}$ and with $h$ the diagonal of $V^{-1}YV$ give $r_q(f(A);\kappa_2(V)\eta)\le r_q(f(\lambda);\eta)$ and $r_q(f(\lambda);\kappa_2(V)\eta)\le r_q(f(A);\eta)$.

\section{Proof of Theorem~\ref{thm:ksum}}
\label{sup:ksum}
Write $\mu_a=\mu^{(1)}_a$ and $\nu_b=\mu^{(2)}_b$ for the factor eigenvalues.

(a) $F_{t^n}=W_1\diag\bigl(\binom n0,\dots,\binom nn\bigr)W_2^\top$ with $W_1=[\mu_a^{\,j}]_{a,j}$, $W_2=[\nu_b^{\,n-j}]_{b,j}$, $j=0,\dots,n$. For distinct nodes and $n+1\le m$, both Vandermonde factors have full column rank.

(b) Shifting $\mu\mapsto\mu+c$, $\nu\mapsto\nu-c$, we may assume $\mu,\nu>0$. Let $\alpha=-\beta>0$, $\mu_{a_1}<\dots<\mu_{a_m}$, $\nu_{b_1}<\dots<\nu_{b_m}$. From $x^{-\alpha}=\Gamma(\alpha)^{-1}\int_0^\infty t^{\alpha-1}e^{-tx}\,dt$ and the continuous Cauchy--Binet (Andr\'eief) formula,
\begin{multline*}
\det\bigl[(\mu_{a_i}+\nu_{b_j})^{-\alpha}\bigr]_{i,j=1}^m=\Gamma(\alpha)^{-m}\\
\times\int_{0<t_1<\dots<t_m}\det\bigl[e^{-t_k\mu_{a_i}}\bigr]_{i,k}\det\bigl[e^{-t_k\nu_{b_j}}\bigr]_{j,k}\prod_kt_k^{\alpha-1}\,dt .
\end{multline*}
The kernel $e^{xt}$ is strictly totally positive \cite{S-karlin1968}, so both determinants have the sign $(-1)^{m(m-1)/2}$, the integrand is positive, and the minor is nonzero.

(c) On the open convex set $\Omega=\{(\mu,\nu):\mu_a+\nu_b>0\ \forall a,b\}$, $\phi(\mu,\nu)=\det[f(\mu_i+\nu_j)]_{i,j=1}^m$ is real analytic. It suffices to find one point with $\phi\ne0$, because the zero set of a real-analytic function that does not vanish identically on a connected open set is a closed null set \cite{S-mityagin2020}. Take distinct $\xi_i>0$, distinct $\eta_j>0$, $\mu_i=t\xi_i$, $\nu_j=\eta_j$ (other eigenvalues positive) with $t>\max_j\eta_j/\min_i\xi_i$. For $f(x)=x^\beta$, $(t\xi_i+\eta_j)^\beta=(t\xi_i)^\beta\sum_{k\ge0}c_k(t\xi_i)^{-k}\eta_j^k$ with $c_k=\binom\beta k$, and the Cauchy--Binet formula gives the convergent series
\begin{multline*}
\phi=\prod_i(t\xi_i)^\beta\!\!\sum_{0\le k_1<\dots<k_m}\!\!t^{-\sum_lk_l}\prod_lc_{k_l}\\\times\det[\xi_i^{-k_l}]_{i,l}\det[\eta_j^{k_l}]_{j,l}.
\end{multline*}
Its lowest power $t^{-m(m-1)/2}$ arises only from $(k_l)=(0,\dots,m-1)$, with coefficient $\prod_{k<m}c_k\ne0$ ($\beta\notin\N$) times two Vandermonde determinants, so $\phi\ne0$ for large $t$. For $f=\log$, $\log(t\xi_i+\eta_j)=\log(t\xi_i)+\sum_{k\ge1}\frac{(-1)^{k+1}}{k}(t\xi_i)^{-k}\eta_j^k$. The leading term is then $t^{-m(m-1)/2}\log t$ times a nonzero product of the same kind, and all others are $O(t^{-m(m-1)/2})$.

(d) The unfolding of a tensor ring across $\{1,\dots,q\}$ has rank at most $r_0^{\rm TR}r_q^{\rm TR}$. \hfill$\blacksquare$

\emph{Identical factors.} If $H_1=H_2$ has distinct eigenvalues $p_a$, then $p_a>0$ and $F_{t^\beta}=[(p_a+p_b)^\beta]_{a,b}$ is singular if and only if $\beta\in\{0,1,\dots,m-2\}$ \cite[Sec.~1, Thm.~1]{S-bhatia2015inertia}. Hence $r_q(A^\beta)=m$ for all other real $\beta$, and $r_q(A^n)=n+1$ for $n\le m-2$. For $\log A$, a change of scale adds a rank-one matrix to $F_{\log}$ and can make it singular for at most one scale. Table~\ref{tab:exact} confirms nonsingularity for the grid Laplacian with $d\le12$. \emph{Degenerate and several factors.} Equal factor eigenvalues give equal rows or columns of $F_f$, so $r_q(f(A))\le\min(D_1,D_2)$ for the numbers $D_1,D_2$ of distinct factor eigenvalues, with equality for $\beta<0$ by (b) applied to the distinct values. For $J\ge3$ factors, a cut between factors groups each side into one Kronecker sum, and the same holds with $D_1,D_2$ the numbers of distinct sums of the grouped eigenvalues. For three identical factors of size $n$ with distinct eigenvalues, every cut between factors thus has rank $n$ for $\beta<0$. Repeated sums, in contrast, lower the rank, for example to at most $n(n+1)/2$ for two identical factors of size $n$ on each side.

\section{Proof of Theorem~\ref{thm:epsrank} and a Lower Bound}
\label{sup:epsrank}
\emph{The term count.} With $L_\varepsilon=\log(1+3\cdot2^{1+\alpha}/\varepsilon)$ and $U_\varepsilon$ the least $U\ge\max(1,2\alpha)$ with $2U^{(\alpha-1)_+}e^{-U}/\Gamma(\alpha)\le\varepsilon/3$,
\begin{equation}
\label{eq:ralpha}
\mathcal R_\alpha(\varepsilon)=3+\frac{3L_\varepsilon}{2\pi^2}\Bigl(\frac1\alpha\log_+\frac{3}{\varepsilon\,\Gamma(1+\alpha)}+\log U_\varepsilon\Bigr),
\end{equation}
and $\mathcal R_\alpha(\varepsilon)=\frac{3}{2\pi^2\alpha}\log^2(1/\varepsilon)(1+o(1))$ as $\varepsilon\to0$.

(a) Let $B=A/\lambda_{\min}(A)$, with spectrum in $[1,\kappa]$. For $x\ge1$, $u=e^s$ in the Gamma integral gives $x^{-\alpha}=\Gamma(\alpha)^{-1}\int_\R w_x(s)\,ds$ with $w_x(s)=\exp(\alpha s-xe^s)$. The function $w_x$ is entire. On the strip $|\tau|<\pi/3$, $s=\sigma+i\tau$, it decays uniformly as $|\sigma|\to\infty$, and $\int_\R|w_x(\sigma+i\tau)|\,d\sigma=\Gamma(\alpha)(x\cos\tau)^{-\alpha}\le2^\alpha\Gamma(\alpha)x^{-\alpha}$. By \cite[Thm.~5.1]{S-trefethen2014trap}, $|h\sum_{k\in\mathbb Z}w_x(kh)-\Gamma(\alpha)x^{-\alpha}|\le2^{1+\alpha}\Gamma(\alpha)x^{-\alpha}/(e^{2\pi^2/(3h)}-1)$, and $x^{-\alpha}\le1$. Let $y(x)=\Gamma(\alpha)^{-1}h\sum_{k=-k_-}^{k_+}w_x(kh)$. Then $|x^{-\alpha}-y(x)|\le E_1+E_2+E_3$ with
\begin{align*}
E_1&=2^{1+\alpha}/(e^{2\pi^2/(3h)}-1),\\
E_2&\le\frac{h\,e^{-\alpha Kh}}{\Gamma(\alpha)(e^{\alpha h}-1)}\le\frac{e^{-\alpha Kh}}{\Gamma(1+\alpha)},\\
E_3&\le\frac{x^{-\alpha}\Gamma(\alpha,xe^{k_+h})}{\Gamma(\alpha)}\le\frac{\Gamma(\alpha,e^{k_+h})}{\Gamma(\alpha)},
\end{align*}
using $w_x(kh)\le e^{\alpha kh}$ and that $w_x$ decreases on $[k_+h,\infty)$ when $xe^{k_+h}\ge\alpha$. For $U\ge\max(1,2\alpha)$, $\Gamma(\alpha,U)\le2U^{(\alpha-1)_+}e^{-U}$ (for $\alpha>1$ since $u^{\alpha-1}e^{-u/2}$ decreases on $[2(\alpha-1),\infty)$), and the right side decreases in $U$. With $h=2\pi^2/(3L_\varepsilon)$, $k_-=\lceil\log_+(3/(\varepsilon\Gamma(1+\alpha)))/(\alpha h)\rceil$ and $k_+=\lceil\log U_\varepsilon/h\rceil$, each $E_j\le\varepsilon/3$ and $r=k_-+k_++1\le\mathcal R_\alpha(\varepsilon)$. Hence $\nrm{B^{-\alpha}-y(B)}_2\le\varepsilon\nrm{B^{-\alpha}}_2$, and $A^{-\alpha}\approx\sum_kc_ke^{-t_kA}$ with $c_k=\lambda_{\min}^{-\alpha}he^{\alpha kh}/\Gamma(\alpha)$, $t_k=e^{kh}/\lambda_{\min}$. Since $e^{-tA}=\bigotimes_ke^{-tH_k}$ has rank one across every cut between factors, $r_q\le r$ by Lemma~\ref{lem:basic}(a).

(a$'$) On $[1,\kappa]$, the discretization error is already relative (at most $x^{-\alpha}E_1$), and so is $E_3$. Only $E_2$ is absolute. It is at most $\frac\varepsilon3x^{-\alpha}$ for all $x\le\kappa$ if $k_-=\lceil(\log_+(3/(\varepsilon\Gamma(1+\alpha)))+\alpha\log\kappa)/(\alpha h)\rceil$, which adds at most $1+\frac{3L_\varepsilon}{2\pi^2}\log\kappa$ terms. Then $Y=Q\diag(y_\lambda)Q^\top$ with $|(y_\lambda)_i-\lambda_i^{-\alpha}|\le\varepsilon\lambda_i^{-\alpha}$, and $\nrm{(A^{-\alpha}-Y)x}\le\varepsilon\nrm{A^{-\alpha}x}$.

(b) Let $\varepsilon'=\varepsilon\kappa^{\beta-n}$ and $Y$ attain $r_q^{\varepsilon'}(A^{\beta-n})$. Then $\nrm{A^\beta-A^nY}_2\le\lambda_{\max}^n\varepsilon'\lambda_{\min}^{\beta-n}=\varepsilon\nrm{A^\beta}_2$, and $r_q(A^nY)\le(n+1)r_q(Y)$ by Lemma~\ref{lem:basic}(a) and Theorem~\ref{thm:ksum}(a). For the per-signal bound, we take $Y=Q\diag(h)Q^\top$, which commutes with $A$, so $\nrm{(A^\beta-A^nY)x}=\nrm{(A^{\beta-n}-Y)A^nx}\le\varepsilon\nrm{A^\beta x}$. \hfill$\blacksquare$

The upper bound (a) does not depend on $\kappa$. In contrast, the following lower bound, mentioned after Theorem~\ref{thm:epsrank}, grows with $\log\kappa$ until it saturates at $O(\log(1/\varepsilon))$.
\begin{theorem}[lower bound]
\label{thm:lower}
In the setting of Theorem~\ref{thm:epsrank}, let $J=2$, $q=d/2$, let $H_1$ and $H_2$ have the same eigenvalues $\mu_1\le\dots\le\mu_m$, so that $\kappa=\mu_m/\mu_1$, and let $\rho_H$ bound the ratios of consecutive distinct eigenvalues. Let $\alpha>0$, $\varepsilon<\frac12$, $\Theta_H=\rho_H(2^{\alpha+2}+1)^{2/\alpha}$, $m_\kappa=1+\lfloor\log\kappa/\log\Theta_H\rfloor$ and $r_0=\max\{r\ge0:\Theta_H^{-\alpha r}>2(r+1)\varepsilon\}=\frac{\log(1/\varepsilon)}{\alpha\log\Theta_H}(1+o(1))$. Then $r_q^\varepsilon(A^{-\alpha})\ge\min\{m_\kappa,1+r_0\}$.
\end{theorem}
\begin{IEEEproof}
Put $\theta_\alpha=(2^{\alpha+2}+1)^{2/\alpha}$ and $x_1=\mu_1$. While $\theta_\alpha x_i\le\mu_m$, let $x_{i+1}$ be the smallest eigenvalue $\ge\theta_\alpha x_i$. Then $\theta_\alpha\le x_{i+1}/x_i<\Theta_H$, which yields at least $m_\kappa$ points. For $k\le m_\kappa$, $F=[(x_i+x_j)^{-\alpha}]_{i,j=1}^k$ is a submatrix of $F_{t^{-\alpha}}$, and $F=D^{-1}\widetilde FD^{-1}$ with $D=\diag(x_i^{\alpha/2})$, $\widetilde F_{ii}=2^{-\alpha}$ and $0<\widetilde F_{ij}\le u^{|i-j|}$, $u=(2^{\alpha+2}+1)^{-1}$. By Gershgorin, $\lambda_{\min}(\widetilde F)\ge2^{-\alpha}-2u/(1-u)=2^{-\alpha-1}$, so $\sigma_{\min}(F)\ge2^{-\alpha-1}\Theta_H^{-\alpha(k-1)}x_1^{-\alpha}$. With $\nrm{A^{-\alpha}}_2=2^{-\alpha}x_1^{-\alpha}$, Lemma~\ref{lem:certificate} gives $r_q^\varepsilon(A^{-\alpha})\ge k$ whenever $\Theta_H^{-\alpha(k-1)}>2k\varepsilon$. Taking $k=\min(m_\kappa,r_0+1)$ completes the proof.
\end{IEEEproof}
For the one-dimensional Laplacian, $\rho_H\le4$ and $\Theta_H\le324$ for $\alpha=1$.

\section{Details for Section~\ref{sec:spectral}}
\label{sup:spectral}
\emph{Gaussian rough bulk.} Let $\nu_i\sim\mathcal N(0,\sigma^2)$ be independent, $d$ even, $q=d/2$ and $0<p<\frac13$. With probability at least $1-3p$, rank $s+1$ achieves $\nrm{\ell-g^0}_\infty\le\sigma\sqrt{2\ln(2N/p)}$, whereas every $g$ with $\nrm{\ell-g}_2\le\gamma_2\sqrt N$ has
\[
r_q(g)\ge\frac{\bigl(1-2\sqrt{\ln(1/p)/N}-\gamma_2^2/\sigma^2\bigr)N}{\bigl(2N^{1/4}+\sqrt{2\ln(1/p)}\bigr)^2}-1-s,
\]
which is $(1-\gamma_2^2/\sigma^2)\frac{\sqrt N}4(1+o(1))$. Indeed, $\nrm\nu_\infty\le\sigma\sqrt{2\ln(2N/p)}$ with probability at least $1-p$, and the spike construction $g^0$ of Section~\ref{sec:roughness} gives the first claim. Moreover, $\nrm\nu_2^2/\sigma^2\sim\chi^2_N$ and $P(\chi^2_N\le N-2\sqrt{Nx})\le e^{-x}$ \cite[Lemma~1]{S-laurent2000}. Also, $\nu\uf q=\sigma G$ with a standard Gaussian $\sqrt N\times\sqrt N$ matrix $G$, for which $\mathbb E\nrm G_2\le2N^{1/4}$ and $P(\nrm G_2\ge\mathbb E\nrm G_2+t)\le e^{-t^2/2}$ \cite[Thms.~II.6, II.13]{S-davidson2001}. A union bound and \eqref{eq:roughlb} conclude.

\emph{Constants of \eqref{eq:smooth}.} Spikes change $f(\lambda)$ only on their $s$ labels, so $r_q(f(\lambda))\le r_q(f(b))+s$. For the bulk, $\log b=\vartheta\log b_0$. We map $[\min b_0,\max b_0]$ to $[-1,1]$ and let $E_\varrho$ be the Bernstein ellipse with $\varrho=(\kappa_0+\sqrt{2\kappa_0-1})/(\kappa_0-1)$, whose image has real vertices $\min b_0/2$ and $\max b_0+\min b_0/2$. On it, $|\log x|\le M_0:=\pi+\max(|\log(\min b_0/2)|,|\log(3\max b_0/2)|)$, so the Chebyshev truncation $P$ of degree $n$ has $\max|\log-P|\le2M_0\varrho^{-n}/(\varrho-1)$ \cite[Thm.~8.2]{S-trefethen2013}. With $\varrho-1\ge\kappa_0^{-1/2}$ and $\log\varrho\ge(\sqrt{\kappa_0}+1)^{-1}$, this error is at most $\gamma/|\vartheta|$ for $n=\lceil(\sqrt{\kappa_0}+1)\log_+(2|\vartheta|M_0\sqrt{\kappa_0}/\gamma)\rceil$. At the cut between the factors, $r_q(P(b_0))\le n+1$, since the left factors of all $b_0^k=\sum_i\binom ki u^i\otimes v^{k-i}$, $k\le n$, lie in the span of $u^0,\dots,u^n$, and correcting the $s$ spike entries adds at most $s$. \emph{Cuts inside a factor} need structure of the factor spectra. If $u_a=\alpha_0-\alpha_1\cos(\theta a+\phi)$ and $v$ likewise, as for the DST and DCT, then $u^i$ is a trigonometric polynomial of degree $i$ in $\theta a$, and splitting the bits of $a$ at the cut splits each $\cos(m\theta a)$ and $\sin(m\theta a)$ into two products. Hence $P(b_0)$ has rank at most $2n+1$ and $r_q(g)\le s+2n+1$ there. For unstructured factor spectra, no such bound holds.
\section{Circuit Eigenbases (Section~\ref{sec:circuit})}
\label{sup:circuit}
A \emph{brick-wall circuit} of depth $L$ is $C=K_L\cdots K_1$, where layer $K_t$ applies gates $u\in O(4)$ to all bit pairs $(p,p+1)$ with $p\equiv t\pmod2$. It has $n_C\le L\lceil(d-1)/2\rceil$ gates and is applied in $O(LdN)$ operations. For a cut $q$, let $m_q$ be the largest $t\le L$ with $t\equiv q\pmod2$ ($0$ if none). For a class $\mathcal V$ of eigenvector matrices described by $\mathrm{par}(V)$ parameters, the \emph{spectral complexity} $\sspec(A)$ is the least value of $\mathrm{par}(V)+\sum_k2R_{k-1}R_k$ over representations $A=V\diag(e^g)V^{-1}$ with $V\in\mathcal V$ and $g$ a QTT with ranks $R_k$.
\begin{theorem}[circuit eigenbases]
\label{thm:circuitfull}
Let $C$ be a depth-$L$ brick-wall circuit with gates in $O(4)$, $\Lambda=\bigotimes_{k=1}^d\diag(\lambda_{k,0},\lambda_{k,1})$ positive, and $A=C\Lambda C^\top$. (i) $r_q(A^\beta)\le4^{\min(m_q,q,d-q)}\le4^L$ for all $q,\beta$. (ii) $A^\beta=C\diag(e^{\beta g})C^\top$ with $g=\log\diag(\Lambda)$ affine in the bits, so $\sspec(A^\beta)\le6n_C+8d-8$. (iii) If $m_q\le\min(q,d-q)$ and $\beta\ne0$, then $r_q(A^\beta)=4^{m_q}$ for all $(u,\lambda)$ outside a closed null set, and for almost all $(u,\lambda)$ for all $\beta$ outside a discrete set. (iv) If $d\ge2L$, then generically $r_{\rm QTT}(A^\beta)=4^L$ and $\sTT(A^\beta)\ge16^L$.
\end{theorem}
\begin{IEEEproof}
(i) In $A^\beta=K_L\cdots K_1\Lambda^\beta K_1^\top\cdots K_L^\top$, $K_1\Lambda^\beta K_1^\top$ has rank $1$ across an even cut and at most $4$ across an odd one, and each later layer with a gate on $(q,q+1)$ multiplies the rank by at most $16$. Both cases give $4^{m_q}$. (ii) $\beta\sum_k\log\lambda_{k,i_k}$ has QTT rank at most $2$. (iv) follows from (i), (iii) at $q=L$ and Lemma~\ref{lem:basic}(d).
(iii) \emph{Reduction.} Let $m=m_q$. Layers $t>m$ do not cross the cut and are removed (Lemma~\ref{lem:basic}(b)). Let $I_t=\{q-m+t,\dots,q+1+m-t\}$ and call the gates of $K_t$ inside $I_t$ cone gates. Since $m\equiv q\pmod2$, no gate straddles an endpoint of $I_t$, and the other gates of $K_t$ act outside $I_t\supseteq I_{t'}$ ($t'>t$), so they commute with all later cone gates. Hence $K_m\cdots K_1=\mathcal N\widetilde C$, where $\widetilde C$ is the product of the cone gates and $\mathcal N$ has no gate across the cut. By Lemma~\ref{lem:basic}(b), $r_q(A^\beta)=r_m(\widetilde A)$ for $\widetilde A=\widetilde C\Lambda_{I_1}^\beta\widetilde C^\top$ on the $2m$ bits of $I_1$. \emph{Witness.} Write $\diag(\lambda_{k,0}^\beta,\lambda_{k,1}^\beta)=a_kI+b_kZ$ with $Z=\diag(1,-1)$, so $a_k>0$, and $b_k\ne0$ if $\lambda_{k,0}\ne\lambda_{k,1}$. Let $X$ be the bit flip and
\[
u_{\rm B}=\tfrac1{\sqrt2}\left[\begin{smallmatrix}1&0&1&0\\0&1&0&1\\0&1&0&-1\\1&0&-1&0\end{smallmatrix}\right],\ \begin{aligned}u_{\rm B}(Z\otimes I)u_{\rm B}^\top&=X\otimes X,\\ u_{\rm B}(I\otimes Z)u_{\rm B}^\top&=Z\otimes Z.\end{aligned}
\]
Take $u_{\rm B}$ for the cone gates of layer $1$ and swaps in layers $2,\dots,m$. After layer $1$, the block of pair $(2j-1,2j)$ is $\sum_{\sigma\in\{I,X,Z,XZ\}}\omega^{(j)}_\sigma\sigma\otimes\sigma$ with all $\omega^{(j)}_\sigma\ne0$, and the swaps move the left member of pair $j$ to position $j$ and the right member to $m+j$. Hence $\widetilde A=\sum_{\sigma\in\{I,X,Z,XZ\}^m}\omega(\sigma)P(\sigma)\otimes P(\sigma)$ with $P(\sigma)=\sigma_1\otimes\cdots\otimes\sigma_m$. The $4^m$ matrices $P(\sigma)$ are orthogonal in the trace inner product, so $r_m(\widetilde A)=4^m$. \emph{Genericity.} The sum $\Phi$ of the squares of all $4^m\times4^m$ minors of $(A^\beta)\uf q$ is real analytic on $O(4)^{n_C}\times(0,\infty)^{2d}$. Each connected component of $O(4)^{n_C}$ contains a witness. In layer $1$, $u\mapsto u\diag(1,1,1,-1)$ flips the determinant and leaves $uDu^\top$ unchanged for diagonal $D$. In later layers, conjugation by $\mathrm{swap}\cdot\diag(1,1,1,-1)$ moves the $X$-exponents as a swap does and shifts the $Z$-exponents by a $\mathrm{GF}(2)$-linear function of the $X$-exponents. Hence $\widetilde A=\sum_\sigma\pm\omega(\sigma)P_{\rm L}(\sigma)\otimes P_{\rm R}(\sigma)$, where $\sigma\mapsto P_{\rm L}(\sigma)$ and $\sigma\mapsto P_{\rm R}(\sigma)$ are each a bijection onto the Pauli products of one half. The coefficient matrix across the cut is therefore a generalized permutation matrix, and the rank is again $4^m$. So $\Phi\not\equiv0$ on each component, and its zero set is a closed null set \cite{S-mityagin2020}. For fixed $(u,\lambda)$ outside it at $\beta=1$, $\Phi$ is analytic in $\beta$ with isolated zeros.
\end{IEEEproof}
For $d=10$, $L\le4$, Haar-random gates and moderate spectral contrast, the ranks of $A^\beta$, $\beta\in\{-1,\frac12,2\}$, attain the bound (i) at every cut, whereas the spectral description has $102$--$210$ parameters for $L=1,\dots,5$. The $10^{-4}$-ranks are $2$--$8$ times smaller than $4^L$ for $L\ge4$ (\texttt{exp\_circuit.py}).

\section{Experiments 1 and 2}
\label{sup:exact}
\begin{figure}[t]
\centering
\includegraphics[width=\columnwidth]{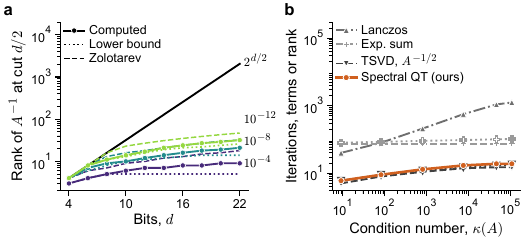}
\caption{Experiment 1. \textbf{a},~Exact rank $2^{d/2}$ (black) of $A^{-1}$ at $q=d/2$, normwise $\varepsilon$-ranks (solid, labeled by $\varepsilon$), certified lower bounds (dotted) and the Zolotarev bound (dashed). A gap between the black and solid lines means that floating point hides the exact rank growth. \textbf{b},~Lanczos iterations, exponential-sum terms and TSVD ranks of $A^{-1/2}$ (normwise filled, per-signal open) and the $\gamma$-rank of $\log\lambda$ that certifies all $|\beta|\le2$, versus $\kappa$ ($d=18$, $y=A^{-1/2}x$, accuracy $10^{-6}$). A rising curve means a cost that grows with $\kappa$.}
\label{fig:ranks}
\end{figure}

\emph{Experiment~1.} For the grid Laplacian of Section~\ref{sec:numerics} with $\tau=0$ and $d\le12$, the exact ranks $r_{d/2}(f(A))$ computed in 150-digit arithmetic equal the values of Theorem~\ref{thm:ksum} but are not observable in double precision (Table~\ref{tab:exact}). Fig.~\ref{fig:ranks}(a) contrasts the exact rank $2^{d/2}$ of $A^{-1}$, up to $2048$, with normwise $\varepsilon$-ranks, which grow only from $4$ to $32$ for $d=4,\dots,22$ at $\varepsilon=10^{-12}$ ($\kappa\le1.7\times10^6$). Lemma~\ref{lem:certificate} certifies lower bounds up to $26$, the Zolotarev bound \cite{S-beckermann2017} gives $47$, and $\lfloor\mathcal R_1(\varepsilon)\rfloor=149$. Fig.~\ref{fig:ranks}(b) varies $\kappa$ from $9$ to $1.1\times10^5$ at $d=18$. Lanczos needs $40$--$1250$ iterations, the normwise exponential sum $75$ terms for every $\kappa$, and the per-signal sum $80$--$103$ (Theorem~\ref{thm:epsrank}(a$'$)). The TSVD $\varepsilon$-rank of $A^{-1/2}$ grows from $5$ to $15$ (normwise) and from $6$ to $18$ (per-signal), and the $\gamma$-rank of $\log\lambda$ that certifies all $|\beta|\le2$ grows from $6$ to $19$.

\begin{table}[t]
\centering\footnotesize\setlength{\tabcolsep}{3.2pt}
\caption{Experiment 1. Exact TT-matrix ranks at $q=d/2$ of functions of $A=H\otimes I+I\otimes H$ ($n=2^{d/2}$) in 150-digit arithmetic, smallest relative singular value of $(A^{-1})\uf q$, and numerical rank of $A^{-1}$ in double precision (tolerance $10^{-12}$)}
\label{tab:exact}
\begin{tabular}{rrcccccc}
\toprule
$d$ & $A$ & $A^2$ & $A^{\pm1/2}$ & $A^{-1}$ & $\log A$ & $\sigma_n/\sigma_1$ of $A^{-1}$ & double\\
\midrule
$4$ & $2$ & $3$ & $4$ & $4$ & $4$ & $9.0\times10^{-5}$ & $4$\\
$6$ & $2$ & $3$ & $8$ & $8$ & $8$ & $1.6\times10^{-10}$ & $8$\\
$8$ & $2$ & $3$ & $16$ & $16$ & $16$ & $2.3\times10^{-22}$ & $11$\\
$10$ & $2$ & $3$ & $32$ & $32$ & $32$ & $2.0\times10^{-46}$ & $15$\\
$12$ & $2$ & $3$ & $64$ & $64$ & $64$ & $5.5\times10^{-95}$ & $18$\\
\midrule
Thm.~\ref{thm:ksum} & $\le2$ & $3$ & $n$ & $n$ & $n$ & & \\
\bottomrule
\end{tabular}
\end{table}

\emph{Experiment~2a.} Table~\ref{tab:bench} gives the data of Fig.~\ref{fig:bench}.

\begin{table}[t]
\centering
\caption{Experiment 2a at $N=2^{20}$ ($\kappa\approx800$, target $10^{-6}$). Relative output errors for one random $x$ and times [s]. p.s.\ marks the per-signal criterion}
\label{tab:bench}
\setlength{\tabcolsep}{2.6pt}
\footnotesize
\begin{tabular}{@{}lrrrrrr@{}}
\toprule
 & \multicolumn{3}{c}{$\beta=-\frac12$} & \multicolumn{3}{c}{$\beta=\frac12$}\\
\cmidrule(lr){2-4}\cmidrule(lr){5-7}
method & error & online & offline & error & online & offline\\
\midrule
Spectral QT (ours) & $1.1\mathrm{e}{-10}$ & $0.11$ & $0.63^{a}$ & $2.0\mathrm{e}{-11}$ & $0.14$ & $^{a}$\\
dense spectrum & ref. & $0.11$ & -- & ref. & $0.11$ & --\\
Lanczos$^{b}$ & $4.4\mathrm{e}{-8}$ & $10.9$ & -- & $3.7\mathrm{e}{-8}$ & $6.2$ & --\\
exp.\ sum$^{c}$ & $1.0\mathrm{e}{-5}$ & $11.8$ & $8.0$ & $7.7\mathrm{e}{-7}$ & $16.9$ & $11.5$\\
exp.\ sum, p.s.$^{c}$ & $3.8\mathrm{e}{-7}$ & $14.0$ & $9.2$ & $6.8\mathrm{e}{-7}$ & $13.8$ & $9.3$\\
TSVD direct$^{d}$ & $5.0\mathrm{e}{-7}$ & $1.68$ & $3.7$ & $1.9\mathrm{e}{-8}$ & $1.44$ & $3.5$\\
direct, p.s.$^{d}$ & $1.4\mathrm{e}{-7}$ & $1.84$ & $3.9$ & $1.2\mathrm{e}{-9}$ & $1.69$ & $4.0$\\
\bottomrule
\end{tabular}\\[2pt]
\parbox{\columnwidth}{\scriptsize\raggedright
$^{a}$One offline phase for all $|\beta|\le2$, with $\gamma_t=5.0\times10^{-7}$, certificate $\bar\gamma=1.8\times10^{-7}$ and actual $\gamma=2.1\times10^{-9}$. $^{b}$$210$ / $110$ iterations. $^{c}$$75$ / $110$ terms (normwise), $91$ / $91$ (p.s.). $^{d}$Rank $11$ / $10$ (normwise), $12$ / $12$ (p.s.) at $q$.
Stored parameters are $8.0\times10^3$ (Spectral QT) and $1.0\times10^6$ (dense spectrum) for \emph{all} $\beta$, and $0.8$--$1.2\times10^8$ (exp.\ sum) and $1.0$--$1.3\times10^7$ (direct, QTT factors $5.1\times10^4$) for \emph{one} $\beta$.}
\end{table}

\begin{figure}[t]
\centering
\includegraphics[width=\columnwidth]{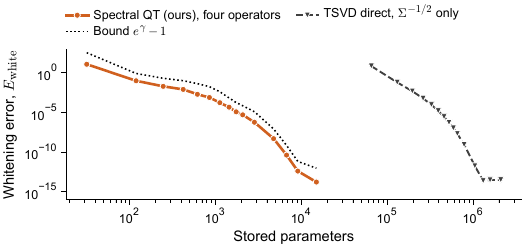}
\caption{Experiment 2c ($\Sigma=A^{-3/2}$, $N=2^{16}$). Whitening error versus stored parameters. One QTT serves four operators, whereas TSVD serves only $\Sigma^{-1/2}$. Lower left is better. Ours below the dotted bound $e^\gamma-1$ means that the certificate holds.}
\label{fig:whiten}
\end{figure}

\emph{Experiment~2c.} We take $\Sigma=A^{-3/2}$ (Matérn smoothness $\frac12$, an exponential-type covariance) with $\tau=1/32$ on $N=2^{16}$ points ($\kappa(\Sigma)=4.1\times10^3$), whose coloring and whitening operators $A^{\mp3/4}$ have maximal exact rank (Section~\ref{sup:ksum}). One QTT $g_R$ of $\log\lambda_\Sigma$ with rank cap $R$ serves whitening, coloring, precision and covariance \eqref{eq:closure}, and we evaluate the metrics of Section~\ref{sec:spmetrics} exactly in $V$. At $R=8$ ($1448$ parameters), $\gamma=7.0\times10^{-4}$, $E_{\rm white}=4.8\times10^{-5}$ and $\nrm{\widehat W\Sigma\widehat W^\top-I}_2=e^\gamma-1$, so the bound is attained. The KL divergence per dimension is $5.6\times10^{-10}$, and the coloring error $\mathrm{RMS}(e^{-\delta}-1)$ is $4.8\times10^{-5}$. At $R=16$, all errors are below $10^{-7}$ (Fig.~\ref{fig:whiten}). TSVD direct approximations reach the weaker normwise error $10^{-4}$ with Kronecker ranks $5$, $7$, $4$ and $6$ at $q$, in four representations of $2.6$--$4.6\times10^5$ parameters. At equal rank at the single cut $q$, each is more accurate for its own operator, because the QTT also compresses the other $d-2$ cuts and serves all four. With $M$ Gaussian samples, $\mathbb E\nrm{\widehat C-I}_F^2/N=E_{\rm white}^2+(N\overline{e^{\delta}}^{\,2}+\overline{e^{2\delta}})/M$, where $\overline{e^{k\delta}}$ is the mean of $e^{k\delta_i}$. The measured errors match this formula to three or four digits for $R\le8$ ($\alpha=2$, $N=4096$, $M=2\times10^5$).

\section{Spiked and Rough Spectra}
\label{sup:spikerough}
\emph{Spikes.} We add $s$ spikes of log-height $U[2,6]$ at random labels to a flat bulk and to the Matérn bulk $(\tau+\mu_a+\mu_b)^{-2}$, $\tau=1/32$, $N=2^{16}$ (five draws). The smallest uniform rank cap with $\gamma\le10^{-3}$ is at most $s$ for the flat bulk. For the Matérn bulk, whose own computed rank is $8$, it is at most $8+s$ ($8,9,10,12,15.6,24,37$ for $s=0,1,2,4,8,16,32$), as the spike term of \eqref{eq:smooth} predicts. The heights do not matter, but the rank budget does. With a cap of $16$, $\gamma$ is $6\times10^{-4}$ for $s=8$ and $2.8$ for $s=16$.

\begin{figure}[t]
\centering
\includegraphics[width=\columnwidth]{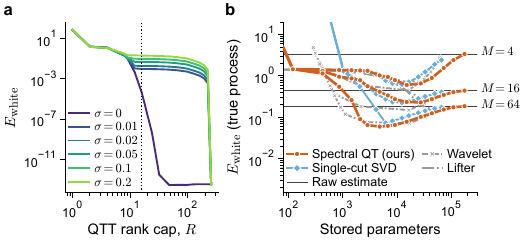}
\caption{\textbf{a},~Whitening error versus QTT rank cap for roughness levels $\sigma$ (Matérn bulk, $8$ spikes, dotted at $R=16$). A plateau means an error set by the roughness. \textbf{b},~Whitening error versus stored parameters for spectra estimated from $M$ snapshots, with QTT truncation, wavelet thresholding, single-cut SVD and lifter. Horizontal lines mark the raw estimate for each $M$, and a curve below its line improves on it.}
\label{fig:rough}
\end{figure}

\emph{Roughness.} We add Gaussian roughness of level $\sigma$ to the Matérn bulk with $8$ spikes. Once the cap covers bulk and spikes, the whitening error stalls at the roughness level ($E_{\rm white}=0.0098,\dots,0.21$ at $R=16$ for $\sigma=0.01,\dots,0.2$, Fig.~\ref{fig:rough}(a)), within the RMS form $e^{\gamma_+}\nrm\delta_2/\sqrt N$ of the whitening bound. Reaching $E_{\rm white}\le0.01$ takes $R=12$ for $\sigma=0$ but $R\ge128$ for $\sigma\ge0.02$, which needs more parameters than the $N$ entries of the dense spectrum. The lower bounds \eqref{eq:roughlb} at $q$ are $80$--$210$, of order $\sqrt N=256$.

\emph{Estimated spectra.} For spectra estimated from $M\in\{4,16,64\}$ snapshots (noise level $\sqrt{\psi'(M/2)}=0.80,0.36,0.18$), Fig.~\ref{fig:rough}(b) compares QTT truncation with three smoothers of the log-spectrum whose parameters are chosen with knowledge of the truth. These are the cepstral lifter, soft wavelet thresholding \cite{S-moulin1994wavelet,S-walden1998wavelet} and the truncated SVD at the single cut $q$. Wavelet thresholding achieves the smallest whitening error of the true process for $M=4,16$ ($0.45$, $0.15$, versus QTT $0.61$, $0.23$ and raw $3.38$, $0.44$), and QTT truncation for $M=64$ ($0.060$, versus wavelet $0.072$ and raw $0.19$). The lifter has the smallest RMS log-spectral error for $M=4,16$, but it flattens the spectral lines, which dominate the whitening error. For $M\le16$, no method recovers the lines, whose singular values lie below the noise edge $2\sqrt{\psi'(M/2)}N^{1/4}$. QTT truncation is thus a competitive smoother, not a uniformly superior one. Table~\ref{tab:split} splits its error as in \eqref{eq:split}. The compression error is almost as large as the estimation error and nearly opposite to it, so the total error is $2$--$4$ times smaller, as \eqref{eq:pythag} predicts for $M\le16$. Without compression the certificate is zero although the accuracy is worst, so it cannot select the rank for estimated spectra.

\begin{table}[t]
\centering
\caption{Estimation versus compression error at the best QTT rank (RMS, five-draw means). The prediction is from \eqref{eq:pythag}, and corr.\ is the correlation of $\delta_{\rm est}$ and $\delta_{\rm QTT}$ (at most $-0.82$ per draw)}
\label{tab:split}
\footnotesize
\begin{tabular}{rrrrrr}
\toprule
$M$ & $\delta_{\rm est}$ & $\delta_{\rm QTT}$ & $\delta$ & prediction & corr.\\
\midrule
4 & $0.803$ & $0.703$ & $0.387$ & $0.381$ & $-0.87$\\
16 & $0.365$ & $0.319$ & $0.178$ & $0.170$ & $-0.86$\\
64 & $0.178$ & $0.176$ & $0.044$ & $0.027$ & $-0.97$\\
\bottomrule
\end{tabular}
\end{table}

\section{Experiment 3: EEG}
\label{sup:eeg}
\emph{Joint diagonalization.} The model assumes that $V=U_S\otimes D_T$ diagonalizes the covariance $\Sigma$. Unbiased U-statistics over pairs of test epochs from different runs estimate $\rho=\nrm{\mathrm{offdiag}(V^\top\Sigma V)}_F/\nrm{\diag(V^\top\Sigma V)}_F$ without Gaussian assumptions. Across subjects, $\rho=0.20$--$1.32$ (mean $0.53$), against $0$--$0.31$ for the spatial basis alone. Most off-diagonal energy therefore comes from the temporal DCT, which diagonalizes a stationary covariance only approximately at $T=256$. All six models of Section~\ref{sec:eeg} share this approximation, so the comparison ranks them within this model class. The Kronecker MLE below is not diagonal in $V$.

\emph{Few snapshots.} Table~\ref{tab:eegsweep} complements Fig.~\ref{fig:eeg}(d). At $M=8$, all smoothers exceed the Gaussian cap, and the separable and lifter models have a lower mean NLL than the Spectral QT model, which suggests effects outside the Gaussian noise model. The recorded outputs hold per-subject results for all training epochs (\texttt{expG.json}). We redrew Fig.~\ref{fig:eegdenoise} with the evaluation's protocol and noise realization (\texttt{realdata\_examples.py}). The selected rank ($6$) and the SNRs over all $312$ test epochs ($11.96$ and $12.00$~dB) match the records, and with all $700$ training epochs both give $12.23$~dB.

\begin{table}[t]
\centering
\caption{Few-snapshot sweep, $10$ subjects. Mean $\Delta$NLL versus the raw estimate ($\times10^{-2}$, in parentheses the subjects in which Spectral QT is better), mean Wiener SNR gain of Spectral QT [dB] and median selected rank $R$. The Gaussian cap is $-8.53$, $-3.61$, $-1.68$, $-0.81$, $-0.40$, $-0.20$}
\label{tab:eegsweep}
\setlength{\tabcolsep}{1.3pt}
\footnotesize
\begin{tabular}{@{}rrrrrrrr@{}}
\toprule
$M$ & Spectral QT & separable & lifter & wavelet & single-cut SVD & SNR & $R$\\
\midrule
$8$ & $-24.9$ & $-64.2$ ($3$) & $-61.2$ ($4$) & $-9.8$ ($10$) & $-20.6$ ($8$) & $0.164$ & $6$\\
$16$ & $-4.6$ & $0.4$ ($8$) & $-4.2$ ($7$) & $-1.7$ ($10$) & $-4.8$ ($7$) & $0.096$ & $8$\\
$32$ & $-1.8$ & $5.6$ ($10$) & $-1.1$ ($10$) & $-1.0$ ($10$) & $-1.8$ ($8$) & $0.057$ & $8$\\
$64$ & $-0.9$ & $7.0$ ($10$) & $-0.4$ ($10$) & $-0.4$ ($10$) & $-0.9$ ($9$) & $0.020$ & $12$\\
$128$ & $-0.4$ & $7.7$ ($10$) & $-0.2$ ($10$) & $-0.2$ ($10$) & $-0.4$ ($7$) & $0.012$ & $12$\\
$256$ & $-0.2$ & $8.0$ ($10$) & $-0.1$ ($10$) & $-0.1$ ($10$) & $-0.2$ ($9$) & $0.005$ & $16$\\
\bottomrule
\end{tabular}
\end{table}

\emph{Kronecker MLE, $105$ subjects.} We use S001--S109 except S088, S092, S100 and S104 (irregular sampling rates or run lengths) with the protocol of Section~\ref{sec:eeg} (\texttt{expJ\_eeg\_extended.py}). The flip-flop iteration \cite{S-dutilleul1999mle,S-werner2008kronecker} alternates $\Sigma_S=\frac{1}{MT}\sum_mX_m\Sigma_T^{-1}X_m^\top$ and $\Sigma_T=\frac{1}{64M}\sum_mX_m^\top\Sigma_S^{-1}X_m$ with $\operatorname{tr}\Sigma_T=T$ until both change by less than $10^{-9}$ ($14$--$21$ iterations). In the eigenbasis $V'=U_S'\otimes U_T'$ of the MLE, its log-spectrum $\log\lambda_S\oplus\log\lambda_T$ has rank two at the space$|$time cut. We estimate the raw log-spectrum in $V'$ and truncate it in QTT format with the cap selected on runs R09--R10 (cap $16$ in $71$ subjects). For $M=128$ and $32$, the $M$ epochs are drawn from the training runs, and the bases, the MLE and the caps (two-fold cross-validation) are estimated from them. Table~\ref{tab:kron} summarizes the held-out NLL. The MLE beats the Spectral QT model in $V'$ only in S021, S040 and S043 (by $0.009$--$0.021$). In S021, validation also selected rank $2$ in the DCT basis, which explains the small positive mean difference to the raw model there.
\begin{table}[t]
\centering
\caption{EEG, $105$ subjects. Mean held-out NLL per coefficient and mean paired differences (in parentheses the subjects in which the first model is better). Standard errors are $\le0.012$ and Wilcoxon $p\le2\times10^{-10}$, except $p=0.009$ for raw estimate ($V'$) $-$ MLE at $M=32$}
\label{tab:kron}
\scriptsize
\setlength{\tabcolsep}{0.9pt}
\begin{tabular}{@{}lccc@{}}
\toprule
 & all epochs & $M=128$ & $M=32$\\
\midrule
DCT basis, raw estimate & $2.3329$ & $2.3556$ & $2.4363$\\
DCT basis, Spectral QT & $2.3333$ & $2.3501$ & $2.4123$\\
DCT basis, separable & $2.3900$ & $2.4073$ & $2.4640$\\
Kronecker MLE & $2.1423$ & $2.1642$ & $2.3156$\\
$V'$, raw estimate & $2.1121$ & $2.1427$ & $2.3364$\\
$V'$, Spectral QT & $\mathbf{2.1121}$ & $\mathbf{2.1379}$ & $\mathbf{2.3060}$\\
\midrule
Spectral QT ($V'$) $-$ MLE & $-0.0302$\,($102$) & $-0.0263$\,($100$) & $-0.0096$\,($92$)\\
raw estimate ($V'$) $-$ MLE & $-0.0302$\,($102$) & $-0.0215$\,($96$) & $+0.0209$\,($44$)\\
Spectral QT $-$ raw estimate ($V'$) & $-0.00003$ ($95$) & $-0.0048$ ($104$) & $-0.0305$ ($105$)\\
MLE $-$ Spectral QT (DCT) & $-0.191$ ($104$) & & \\
Spectral QT $-$ raw estimate (DCT) & $+0.0004$ ($101$) & $-0.0055$ ($105$) & $-0.0240$ ($105$)\\
\bottomrule
\end{tabular}
\end{table}

\section{Experiment 4: Sea-Surface Temperature}
\label{sup:sst}
\emph{Data.} We use daily anomalies of NOAA OISST v2.1 \cite{S-huang2021oisst} (variable \texttt{anom} of \texttt{ncdcOisst21Agg\_LonPM180}, NOAA CoastWatch ERDDAP, downloaded 9 November 2026) on cell centers $44.875^\circ$S--$13.125^\circ$S, $80.125^\circ$E--$111.875^\circ$E, a $128\times128$ box without land cells. Of the $16436$ days from 1 September 1981 to 31 August 2026, $15240$ are present. We use only gap-free runs, do not interpolate, and remove the per-cell training mean (\texttt{expK\_sst.py}).

\emph{Models.} We estimate the log-spectrum in the three-dimensional DCT-II basis as for EEG, and its QTT uses the $d=22$ binary digits with time first. The held-out NLL of the last $8$ training segments, fitted on the first $30$, selects the cap ($16$, with caps $8$--$32$ within $10^{-4}$), and the QTT is then computed from all $38$ segments. It changes the raw estimate by at most $\hat\gamma=1.43$, whereas the certificate $\bar\gamma$ is $301$ ($\bar\gamma=5.9$, $\hat\gamma=0.39$ for EEG). We therefore select ranks on data. The separable model is the least-squares additive fit, and the Matérn-type spectrum $s\,b^{-\alpha}$ is fitted by Whittle likelihood ($\alpha=4.123$). For the $\alpha$-sweep, $\log b$ is compressed once with tolerance $\log(1+10^{-6})/6$ ($24778$ numbers).

\emph{Kriging.} In each test segment, $64$ cubes of $8\times8\times8$ entries are hidden at random positions, at least half a cube apart and one cube from the boundary. We solve $Q_{HH}x_H=-Q_{HO}x_O$ with $Q=V\diag(e^{-g})V^\top$ by CG with a block-Jacobi preconditioner built from the exact $512\times512$ blocks of the holes, in at most $4$ iterations to residual $10^{-6}$. A conditional sample is $u_H+\mathrm{krig}(x-u)$ with $u=V\diag(e^{g/2})w$. Sixteen samples on each of the first $8$ test segments give the CRPS \cite{S-gneiting2007scoring} and the coverage of $\pm1.645$ sample standard deviations (Table~\ref{tab:sstmain}). Whitening the test segments leaves variance $0.65$--$0.67$ for the QTT, raw and Matérn-type models and $1.76$ for the separable model. The lower variance suggests that the test years are less variable, consistent with slightly wide intervals.

\begin{table}[t]
\centering
\caption{Experiment 4, $N=2^{22}$, $13$ test segments. Stored numbers, held-out NLL per coefficient, Wiener SNR [dB] at $0$~dB, kriging RMSE [$^\circ$C], and CRPS and $90\%$ coverage ($8$ segments)}
\label{tab:sstmain}
\footnotesize\setlength{\tabcolsep}{2.6pt}
\begin{tabular}{@{}lrcccccc@{}}
\toprule
model & numbers & NLL & SNR & RMSE & CRPS & cover.\\
\midrule
Spectral QT & $7848$ & $\mathbf{-3.2696}$ & $\mathbf{15.48}$ & $\mathbf{0.0765}$ & $\mathbf{0.0443}$ & $0.920$\\
raw estimate & $4.2\times10^6$ & $-3.2603$ & $15.44$ & $0.0788$ & $0.0458$ & $0.907$\\
Matérn-type & $5$ & $-3.1228$ & $14.62$ & $0.1108$ & $0.0590$ & $0.878$\\
separable & $510$ & $-2.7121$ & $7.35$ & $0.1704$ & $0.1027$ & $0.513$\\
training mean & -- & -- & -- & $0.8161$ & -- & --\\
\bottomrule
\end{tabular}
\end{table}

\emph{Prediction maps.} We redrew Fig.~\ref{fig:sstmaps} for the first test segment (window $25^\circ$S--$19^\circ$S, $96.5^\circ$E--$108^\circ$E) with the evaluation's hole placement, random numbers and tolerance (\texttt{realdata\_examples.py}), reproducing the recorded RMSEs.

\emph{Single realization.} The longest gap-free run (from 29 July 1998, $8273$ days) gives $4096$ training and $4096$ test days ($N=2^{26}$). The per-cell mean is taken over all days before the test half. The raw estimate $\log P-\psi(\frac12)-\log2$ has noise level $\pi/\sqrt2=2.2214$. Caps $2$--$16$ change it by more ($2.2397$--$2.2216$), cap $32$ by just less, and the selected cap $16$ ties the best held-out NLL ($-3.17874$, cap $8$).

\emph{Timings.} We computed the numbers twice with identical results. One kriging solve takes $4.5$--$5.0$~s, but we did not check for an idle machine.

\section{Implementation}
\label{sup:impl}
\emph{Software and timing.} We use Python~3.11.9, NumPy~1.26.4, SciPy~1.13.1 (\texttt{scipy.fft} with all threads) and PyWavelets on an Intel Core i7-1365U laptop (10 cores, 32~GB, Windows~11). Timings of Experiments~2a, 2b and~3a are minima over two complete passes. Each pass started only when no other Python process had run for five minutes and was kept only if none appeared (checked every $10$~s). Earlier passes overlapped by other jobs changed times by $10$--$35\%$, but not the ordering of methods, $K^\ast<1$ in Cases~I and~II, ranks or term counts.
\emph{Methods.} Lanczos is the two-pass variant without reorthogonalization, stopped when the coefficients of all requested functions change by less than $\varepsilon/10$ over ten steps. The exponential sums are the constructions of Theorem~\ref{thm:epsrank}(a) and (a$'$), pruned from both ends while the absolute or relative error on $4002$ logarithmic grid points in $[\lambda_{\min},\lambda_{\max}]$ stays below target. The shared dictionary of Experiment~2b uses one step $h$ for all $\alpha\in[1,2]$ and applies $A^\beta=A^nA^{-\alpha}$. Direct approximations are TSVDs of $F_{t^\beta}$ with the smallest rank meeting the normwise or per-signal target, with dense factors. Algorithm~\ref{alg:spectral} truncates at the threshold $\gamma_t/(d-1)$ or at a rank cap (row-major reshapes, most significant bit first). The smoothers are the cepstral lifter (lowest DCT-II coefficients), soft wavelet thresholding (Daubechies-4) and the truncated SVD at the cut between the axes.

\emph{Experiment~3a.} We apply the four operators of Table~\ref{tab:eegfamily} to all test epochs. The spectral, dense and per-operator routes use $U_S^\top X$, a DCT-II in time, an elementwise product and the inverse transforms (\texttt{expH\_peroperator.py} for the last). The direct routes use $\sum_jA_jXB_j$ from the TSVD of $f(e^g)$ at the per-signal error $\varepsilon$ (timed on $32$ epochs and scaled). Lanczos uses $2\cdot3200$ matrix--vector products per epoch, a lower bound since its errors are above target.

\emph{Reproducibility.} All scripts (\texttt{experiments/*.py}), their logs and JSON outputs and the figure scripts are available from the author on request. The EEG data are downloaded from PhysioNet by \texttt{data/download\_eeg.sh}, and the temperature data are the ERDDAP subset of Section~\ref{sup:sst}.

\end{document}